\documentclass[letterpaper,11pt]{article}

\usepackage[margin=1in]{geometry}

\pdfoutput=1
\usepackage{amsmath,amssymb,amsthm,mathtools}

\usepackage{booktabs}
\usepackage{array}
\usepackage{algorithm}
\usepackage[noend]{algpseudocode}
\usepackage{xcolor}
\usepackage{dsfont}
\usepackage[skins]{tcolorbox}
\usepackage{tikz}
\usetikzlibrary{arrows.meta,positioning,calc,decorations.pathreplacing,patterns,backgrounds,shapes.geometric}

\usepackage{thm-restate}
\theoremstyle{plain}
\newtheorem{theorem}{Theorem}
\newtheorem{lemma}[theorem]{Lemma}
\theoremstyle{definition}
\newtheorem{definition}[theorem]{Definition}

\usepackage{enumerate}

\newcommand{\R}{\mathbb{R}}
\newcommand{\eps}{\varepsilon}
\newcommand{\Otil}{\widetilde{O}}

\newcommand{\polylog}{\operatorname{polylog}}
\newcommand{\MST}{\mathrm{MST}}

\newcommand{\child}{\mathrm{child}}
\newcommand{\dist}{\mathrm{dist}}
\newcommand{\op}[1]{\textnormal{\textsc{#1}}}
\newcommand{\Count}{\op{Count}}
\newcommand{\Empty}{\op{Empty}}
\newcommand{\Samp}{\op{Samp}}
\newcommand{\calC}{\mathcal{C}}

\usepackage[hidelinks]{hyperref}
\usepackage[capitalize,noabbrev]{cleveref}

\newenvironment{mainthmbox}{%
  \par\medskip
  \begin{tcolorbox}[
    enhanced,
    colback=gray!2!white,
    colframe=black!90,
    boxrule=0.85pt,
    arc=2pt,
    shadow={1.4mm}{-1.4mm}{0mm}{black!85},
    left=8pt,
    right=8pt,
    top=5pt,
    bottom=5pt,
    before skip=8pt,
    after skip=12pt
  ]%
}{%
  \end{tcolorbox}%
}

\begin{document}

\title{Tight Sublinear Bounds for Euclidean MST Estimation
}

\author{
   Amer Krivo\v{s}ija
   \thanks{TU Dortmund, Germany; 
} 
   \and
   Morteza Monemizadeh
   \thanks{Eindhoven University of Technology, The Netherlands;
} 
   \and
   Alexander Munteanu
   \thanks{TU Dortmund, Germany; 
} 
   \and
   Ioannis Psarros
   \thanks{Athena Research Center, Greece; 
}
}

\date{\today}

\maketitle

\begin{abstract}
We study the problem of estimating the Euclidean Minimum Spanning Tree (MST) weight of a set $P\subseteq [\Delta]^d$ of $n$ points with a sublinear number of queries. We consider two important models of access to $P$. In the \emph{sampling model}, $n$ is known, an \emph{emptiness query} reports whether an axis-aligned box contains a point of $P$, and a \emph{sampling query} returns a uniformly random point of $P$. In the \emph{range-counting model}, a query returns the number of points of $P$ in an axis-aligned box. In both models, our algorithm estimates the weight of the MST within a factor of $1\pm\varepsilon$ with probability at least $1-\delta$, using
$n^{(d-1)/(2d-1)}(d/\varepsilon)^{O(d)}\mathrm{polylog}(\Delta)\log(1/\delta)$
queries. In the plane, for constant $\varepsilon$, this amounts to $\widetilde{O}(n^{1/3})$ queries, improving the previous $\widetilde{O}(\sqrt n)$ bound of Driemel et al. [SoCG '25] for range-counting. Finally, we prove lower bounds on the number of queries in these models, showing that for any constant dimension $d\geq 2$ and any constant approximation factor,  $\Omega(n^{(d-1)/(2d-1)})$ queries are necessary. This matches the upper bound up to polylogarithmic factors.
\end{abstract}

\clearpage

\tableofcontents

\clearpage

\section{Introduction}
\label{sec:intro}

Modern geometric datasets, such as LIDAR point clouds, astronomical sky surveys, geographic information tables, and feature embeddings, are frequently far too large to be scanned in full. Instead, applications store them behind spatial indexes ($k$-d trees, quadtrees, range trees, or R-trees) and database engines that natively support lightweight geometric queries. Two classes of primitives are ubiquitous across classical computational geometry and spatial databases: \emph{orthogonal range queries} (reporting either the number of points in an axis-aligned box or merely whether the box is empty) and \emph{uniform random sampling} of input data points. A \emph{sublinear algorithm} seeks to estimate a global geometric attribute of an $n$-point dataset $P$ while making $o(n)$ queries.

Among global geometric quantities, the weight $\MST(P)$ of a Euclidean minimum spanning tree of $P$ is one of the most fundamental. It governs single-linkage hierarchical clustering, Steiner network design, spatial dispersion, and $0$-dimensional topological persistence. In general metric spaces accessed via pairwise distance queries, Czumaj and Sohler~\cite{CzumajS09}, building on the connected-component counting paradigm of Chazelle, Rubinfeld, and Trevisan~\cite{DBLP:journals/siamcomp/ChazelleRT05} for bounded-degree graphs, showed how to $(1\pm\eps)$-approximate $\MST(P)$ in $\Otil(n/\eps^{O(1)})$ queries. While sublinear in the $\binom{n}{2}$ pairwise distances, $\Omega(n)$ distance queries are provably necessary in general metrics because a single isolated outlier can dominate $\MST(P)$.

Breaking the $\Omega(n)$ barrier requires exploiting Euclidean geometry through spatial queries. In $\R^d$, Czumaj, Erg\"{u}n, Fortnow, Magen, Newman, Rubinfeld, and Sohler~\cite{czumaj2003sublinear} achieved a $(1\pm\eps)$-approximation using $\Otil(\sqrt{n}\cdot\mathrm{poly}(1/\eps))$ queries, assuming access to a minimal bounding cube, orthogonal range-emptiness queries, uniform point sampling, and specialized {approximate nearest-neighbor queries in directional cones}. Very recently, Driemel, Monemizadeh, Oh, Staals, and Woodruff~\cite{DriemelM0SW25} initiated the study of Euclidean MST estimation using standard orthogonal range-counting queries alone.
This model can be related to queries returning the $i$-th point in a range (Czumaj and Sohler~\cite{CzumajS01}; see also~\cite{monemizadeh2023facility}). 

For $n$ points in the discrete plane $[\Delta]^2$, Driemel~et~al.~\cite{DriemelM0SW25} gave a $(1\pm\eps)$-approximation with $\Otil(\sqrt{n})$ queries, complemented by an $\Omega(n^{1/3})$ lower bound. Crucially, their algorithm relies on sampling non-empty grid cells almost uniformly at every spatial scale, and they proved that this cell-sampling subproblem \emph{itself} requires $\Omega(\sqrt{n})$ range-counting queries. Consequently, any algorithm built purely on uniform cell sampling hits an inherent $\Omega(\sqrt{n})$ wall, preventing to reveal the true query complexity of Euclidean MST estimation in the plane and in higher dimensions.

In this paper, we resolve this gap for every constant dimension $d \ge 2$ and approximation factor, proving that $\widetilde{\Theta}\big(n^{(d-1)/(2d-1)}\big)$ queries are necessary and sufficient in both standard access models: the orthogonal range-counting and the uniform random sampling models. See \cref{sec:accessmodels} for formal definitions.

\subsection{Our Contributions}

\subparagraph*{Optimal sublinear upper bound.}
To bypass the $\Omega(\sqrt{n})$ barrier of uniform non-empty cell sampling, our algorithm avoids sampling over the entire grid $[\Delta]^d$ at intermediate and fine scales. Instead, a truncated quadtree enumeration down to a branching threshold $B$ isolates all points inside at most $B$ non-empty coarse \emph{chunks} while simultaneously certifying a packing lower bound on $\MST(P)$. Combining exact offline computation at coarse scales, uniform cell-position sampling restricted to the chunks at intermediate scales, and uniform point sampling at fine scales yields optimal dependence on $n$ across all dimensions $d \ge 1$ in both models.

\begin{mainthmbox}
\begin{restatable}[Upper bound]{theorem}{rsMain}
\label{thm:main-intro}
In both the counting and sampling models, there is a randomized algorithm that, for every $d \ge 1$ and $\eps \in (0,1/4]$, outputs with probability at least $7/8$ an estimate $\hat U$ satisfying $(1-2\eps)\MST(P) \le \hat U \le (1+2\eps)\MST(P)$, using 
$n^{(d-1)/(2d-1)} \cdot \Big(\frac{d}{\eps}\Big)^{O(d)} \cdot \polylog\Delta$ 
queries in expectation. Moreover, for any $\delta \in (0,1/2]$, aborting runs that exceed $16$ times the expected query bound and returning the median of $\lceil 8\ln(1/\delta)\rceil$ independent runs achieves the same approximation guarantee with probability at least $1-\delta$, using $n^{(d-1)/(2d-1)} \cdot \Big(\frac{d}{\eps}\Big)^{O(d)} \cdot \polylog\Delta \cdot \log(1/\delta)$ queries in the worst case.
\end{restatable}
\end{mainthmbox}

In the plane ($d=2$), for constant $\eps$, \cref{thm:main-intro} uses $\Otil(n^{1/3})$ queries, improving upon the $\Otil(\sqrt{n})$ bound of Driemel et al.~\cite{DriemelM0SW25} and matching their planar lower bound. For $d=1$, the exponent of $n$ vanishes, giving $\polylog\Delta$ queries (consistent with finding $\min P$ and $\max P$ via dyadic binary search). For every dimension $d \ge 2$, \cref{thm:main-intro} gives the first $o(\sqrt{n})$ bound in both, the counting and sampling access models,
(e.g., $\Otil(n^{2/5})$ in $\R^3$) while completely eliminating an additional directional-cone nearest-neighbor oracle required by the $\Otil(\sqrt{n})$ algorithm of Czumaj et al.~\cite{czumaj2003sublinear,CzumajEFMNRS05}.

\subparagraph*{Matching query lower bound.}
Complementing \cref{thm:main-intro}, we prove an $\Omega\big(n^{(d-1)/(2d-1)}\big)$ query lower bound for every constant dimension $d \ge 2$ and any constant multiplicative approximation factor $c \ge 1$, valid in both models even when queries may inspect arbitrary axis-aligned boxes. Intuitively, to enforce that a randomized algorithm makes many queries, we construct a baseline $n$-point instance $P_0 \subset [0,n]^d$ comprising $R\in \Omega\big(n^{(d-1)/(2d-1)}\big)$ ``cheap'' gadgets and a family of $R$ perturbed instances $P_1,\dots,P_R$, each differing from $P_0$ in a single localized ``expensive'' gadget that inflates $\MST(P_j)$ by a factor larger than $c$. Any successful algorithm would have to distinguish between $P_0$ and any $P_j$. If the gadgets were aligned with the $d$-dimensional grid, then in high dimensions a single axis-aligned box query could gain information on a huge number of gadgets simultaneously by cutting them with its corners. We overcome this complication by planting the gadgets carefully along a sheared integer lattice. As a result, any single axis-aligned box can provably cut only $O(d^2)$ gadgets in multiple dimensions simultaneously such that count, emptiness or uniform sampling responses leak little information about the type of gadget. But since the information gain per query is bounded by $O(d^2)$, and we need information on at least $\Omega(R)$ gadgets to find the single expensive gadget, it implies that a large number of $\Omega(R/d^2)$ queries is required to distinguish between cheap and expensive instances. Notably, the resulting lower bound leaves only a small \emph{polynomial} gap in $d$ and $c$. While closing these remaining gaps is left as an open problem for future research, we stress that the essential dependence on $n$ matches the upper bound, and is tight for any constant $d$, and $c$ up to polylogarithmic terms. 

\begin{mainthmbox}
\begin{theorem}[Lower bound]
\label{thm:lb:main-intro}
Let $d \ge 2$ and $c \ge 1$. There exists $n_0$ such that for every integer $n \ge n_0$, there exist a set $P_0$ of $n$ points in $[0,n]^d$ and $R = \Omega(n^{(d-1)/(2d-1)})$ further $n$-point instances $P_1,\dots,P_R \subset [0,n]^d$ such that every randomized algorithm that, on each $P \in \{P_0,P_1,\dots,P_R\}$, outputs with probability at least $2/3$ a value $v$ satisfying $\MST(P) \le v \le c\,\MST(P)$ using orthogonal range-counting queries (respectively, orthogonal range-emptiness and uniform sampling queries) makes, in expectation on input $P_0$ and hence in the worst case, at least $\Omega\!\left( n^{(d-1)/(2d-1)} \cdot d^{-2-\frac{d}{4d-2}} \cdot c^{-\frac{d}{2d-1}} \right)$ queries.
\end{theorem}
\end{mainthmbox}

\cref{tab:results-comparison} compares \cref{thm:main-intro,thm:lb:main-intro} against prior sublinear Euclidean MST results.

\begin{table}[!ht]
\centering
\caption{Sublinear query complexity for approximating the Euclidean MST weight of $n$ points in $[\Delta]^d$ (suppressing $\polylog(\Delta)$, $(d/\eps)^{O(d)}$, and $\log(1/\delta)$ factors in $\Otil(\cdot)$ for constant $d$ and $\eps$).}
\label{tab:results-comparison}
\resizebox{\textwidth}{!}{%
\renewcommand{\arraystretch}{1.22}%
\begin{tabular}{@{}lllll@{}}
\toprule
\textbf{Work} & \textbf{Dim.} & \textbf{Query Interface} & \textbf{Approx.} & \textbf{Query Complexity} \\
\midrule
Czumaj et al.~\cite{CzumajEFMNRS05} & $d \ge 2$ & Emptiness + Sample + \emph{Cone-ANN} & $1\pm\eps$ & $\Otil(\sqrt{n})$ \\
Czumaj et al.~\cite{CzumajEFMNRS05} & $d \ge 2$ & Emptiness only (deterministic) & $\Omega(n^{1/4})$ & $O(\sqrt{n})$ \\
Driemel et al.~\cite{DriemelM0SW25} & $d = 2$ & Orthogonal range counting & $1\pm\eps$ & $\Otil(\sqrt{n})$ upper, $\Omega(n^{1/3})$ lower \\
\midrule
\textbf{\cref{thm:main-intro} (Ours)} & $d = 2$ & Canonical counting \emph{or} Emptiness + Sample & $1\pm\eps$ & $\mathbf{\Otil(n^{1/3})}$ \\
\textbf{\cref{thm:main-intro} (Ours)} & $d \ge 2$ & Canonical counting \emph{or} Emptiness + Sample & $1\pm\eps$ & $\mathbf{\Otil\!\big(n^{(d-1)/(2d-1)}\big)}$ \\
\textbf{\cref{thm:lb:main-intro} (Ours)} & $d \ge 2$ & Orthogonal counting \emph{or} Emptiness + Sample & $c \ge 1$ & $\mathbf{\Omega\!\big(n^{(d-1)/(2d-1)} d^{-7/3} c^{-2/3}\big)}$ \\
\bottomrule
\end{tabular}%
}
\end{table}

\subsection{Technical Overview}
\label{sec:overview}

In this overview, we suppress factors depending only on $d$ and $\eps$ inside $O(\cdot)$ and $\Omega(\cdot)$ to highlight the interplay between $n$, the threshold $B$, and the spatial scales.

\subparagraph*{From MST weight to multiscale component counting.}
By Kruskal's threshold identity (\cref{lem:integral}), $\MST(P) = \int_0^\infty (\kappa(r)-1)\,dr$, where $\kappa(r)$ is the number of connected components of the $r$-threshold graph $G(r)$ on $P$. Discretizing $r$ geometrically at scales $r_j = (\eps/2)(1+\eps)^j$ reduces MST estimation to approximating $\kappa(r_j)$ at $J = O(\eps^{-1}\log(d\Delta/\eps))$ scales (\cref{lem:discrete}). Crucially, because $\kappa(r_j)$ enters the discretized integral $\sum_j \eps r_j (\kappa(r_j)-1)$ weighted by $\eps r_j$, we do \emph{not} need a $(1\pm\eps)$-multiplicative estimate of $\kappa(r_j)$ at every scale; rather, an \emph{additive} error of $\MST(P)/(J\cdot r_j)=\Theta(\eps\,\MST(P)/(r_j\cdot \log(d\Delta/\eps)))$ suffices across scales. 

To work with canonical range queries at scale $r$, we snap points to the dyadic grid $G_{\lambda(r)}$ of side-length $a(r) \approx \max\{1, \eps r/(2\sqrt{d})\}$. Because each cell has diameter at most $\eps r/2$, replacing $G(r)$ by the $r$-neighborhood graph $H(r)$ on the non-empty cells $\mathcal{N}_{\lambda(r)}$ changes distances by at most $\eps r$, sandwiching its component count $\kappa_H(r)$ tightly between $\kappa((1+\eps)r)$ and $\kappa(r)$ (\cref{lem:sandwich}).

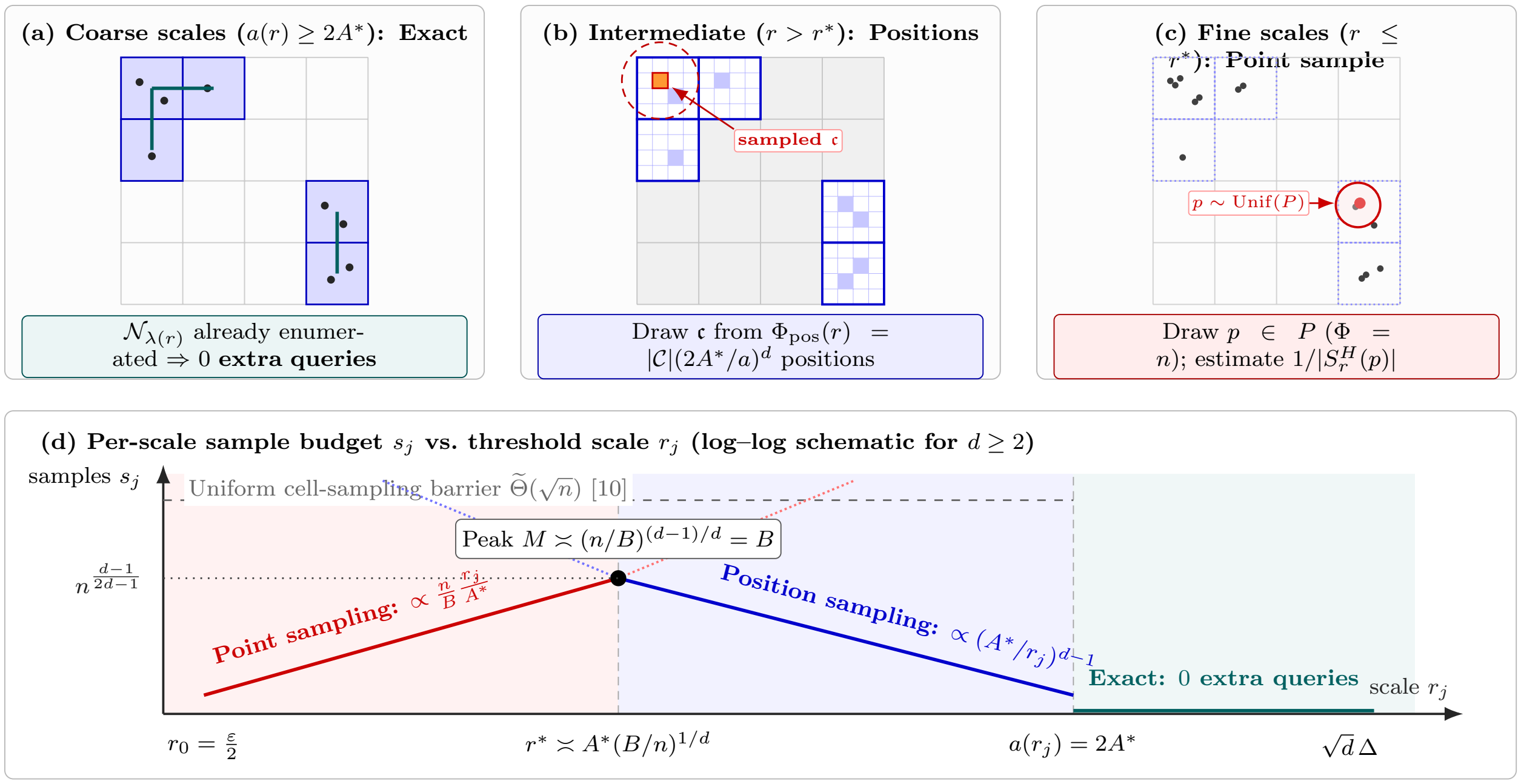
\begin{figure}[t]
\centering
\resizebox{\textwidth}{!}{%
\begin{tikzpicture}[>=Latex, font=\scriptsize]

  \begin{scope}[xshift=0cm, yshift=0cm]
    \draw[rounded corners=3pt, draw=gray!55, fill=gray!2] (-2.95,-2.18) rectangle (2.95,2.42);
    \node[font=\scriptsize\bfseries, text width=5.6cm, align=center, anchor=north] at (0,2.34)
      {(a) Coarse scales ($a(r) \ge 2A^*$): Exact};

    \begin{scope}[xshift=-1.52cm, yshift=-1.26cm, scale=0.76]
      \draw[step=1cm, gray!40, thin] (0,0) grid (4,4);
      \foreach \x/\y in {0/3, 1/3, 0/2, 3/1, 3/0} {
        \filldraw[fill=blue!14, draw=blue!75!black, semithick] (\x,\y) rectangle (\x+1,\y+1);
      }
      \foreach \px/\py in {0.3/3.6, 0.7/3.3, 1.4/3.5, 0.5/2.4, 3.3/1.6, 3.6/1.3, 3.4/0.4, 3.7/0.6} {
        \fill[black!85] (\px,\py) circle (1.8pt);
      }
      \draw[teal!75!black, very thick] (0.5,3.5) -- (1.5,3.5);
      \draw[teal!75!black, very thick] (0.5,3.5) -- (0.5,2.5);
      \draw[teal!75!black, very thick] (3.5,1.5) -- (3.5,0.5);
    \end{scope}

    \node[fill=teal!8, draw=teal!65!black, rounded corners=2pt, inner sep=2.5pt,
          text width=5.3cm, align=center, font=\scriptsize]
      at (0,-1.78) {$\mathcal{N}_{\lambda(r)}$ already enumerated $\Rightarrow$ \textbf{$0$ extra queries}};
  \end{scope}

  \begin{scope}[xshift=6.35cm, yshift=0cm]
    \draw[rounded corners=3pt, draw=gray!55, fill=gray!2] (-2.95,-2.18) rectangle (2.95,2.42);
    \node[font=\scriptsize\bfseries, text width=5.6cm, align=center, anchor=north] at (0,2.34)
      {(b) Intermediate ($r > r^*$): Positions};

    \begin{scope}[xshift=-1.52cm, yshift=-1.26cm, scale=0.76]
      \fill[gray!12] (0,0) rectangle (4,4);
      \draw[step=1cm, gray!45, thin] (0,0) grid (4,4);
      \foreach \x/\y in {0/3, 1/3, 0/2, 3/1, 3/0} {
        \fill[white] (\x,\y) rectangle (\x+1,\y+1);
        \draw[step=0.25cm, blue!28, very thin] (\x,\y) grid (\x+1,\y+1);
        \draw[blue!80!black, thick] (\x,\y) rectangle (\x+1,\y+1);
      }
      \foreach \fx/\fy in {0.25/3.5, 0.5/3.25, 1.25/3.5, 0.5/2.25, 3.25/1.5, 3.5/1.25, 3.25/0.25, 3.5/0.5} {
        \fill[blue!22] (\fx,\fy) rectangle (\fx+0.25,\fy+0.25);
      }
      \filldraw[fill=orange!80, draw=red!80!black, semithick] (0.25,3.5) rectangle (0.5,3.75);
      \draw[red!75!black, densely dashed, semithick] (0.375,3.625) circle (0.62);
      \node[text=red!80!black, font=\tiny\bfseries, fill=white, draw=red!40, rounded corners=1pt, inner sep=1.2pt]
        (snode) at (2.45,2.65) {sampled $\mathfrak{c}$};
      \draw[->, red!75!black, semithick] (snode.north west) -- (0.56,3.52);
    \end{scope}

    \node[fill=blue!7, draw=blue!65!black, rounded corners=2pt, inner sep=2.5pt,
          text width=5.3cm, align=center, font=\scriptsize]
      at (0,-1.78) {Draw $\mathfrak{c}$ from $\Phi_{\mathrm{pos}}(r) = |\calC|(2A^*/a)^d$ positions};
  \end{scope}

  \begin{scope}[xshift=12.70cm, yshift=0cm]
    \draw[rounded corners=3pt, draw=gray!55, fill=gray!2] (-2.95,-2.18) rectangle (2.95,2.42);
    \node[font=\scriptsize\bfseries, text width=5.6cm, align=center, anchor=north] at (0,2.34)
      {(c) Fine scales ($r \le r^*$): Point sample};

    \begin{scope}[xshift=-1.52cm, yshift=-1.26cm, scale=0.76]
      \draw[step=1cm, gray!35, thin] (0,0) grid (4,4);
      \foreach \x/\y in {0/3, 1/3, 0/2, 3/1, 3/0} {
        \draw[blue!45, densely dotted, semithick] (\x,\y) rectangle (\x+1,\y+1);
      }
      \foreach \px/\py in {0.28/3.62, 0.36/3.55, 0.44/3.66, 0.68/3.28, 0.75/3.35, 1.38/3.48, 1.46/3.54,
                           0.48/2.38, 3.28/1.58, 3.35/1.64, 3.58/1.28, 3.38/0.42, 3.45/0.48, 3.68/0.58} {
        \fill[black!75] (\px,\py) circle (1.5pt);
      }
      \fill[red!85!black] (3.35,1.64) circle (2.6pt);
      \draw[red!80!black, thick, fill=red!10, fill opacity=0.35] (3.32,1.61) circle (0.36);
      \node[text=red!80!black, font=\tiny\bfseries, fill=white, draw=red!40, rounded corners=1pt, inner sep=1.2pt]
        (pnode) at (1.55,1.64) {$p \sim \mathrm{Unif}(P)$};
      \draw[->, red!80!black, semithick] (pnode.east) -- (2.94,1.64);
    \end{scope}

    \node[fill=red!7, draw=red!65!black, rounded corners=2pt, inner sep=2.5pt,
          text width=5.3cm, align=center, font=\scriptsize]
      at (0,-1.78) {Draw $p \in P$ ($\Phi = n$); estimate $1/|S^H_r(p)|$};
  \end{scope}

  \begin{scope}[xshift=-2.95cm, yshift=-6.85cm]
    \draw[rounded corners=3pt, draw=gray!55, fill=white] (0,-0.25) rectangle (18.60,4.28);
    \node[font=\scriptsize\bfseries, anchor=north west] at (0.30,4.16)
      {(d) Per-scale sample budget $s_j$ vs.\ threshold scale $r_j$ (log--log schematic for $d \ge 2$)};

    \fill[red!5]  (1.95,0.55) rectangle (7.55,3.50);
    \fill[blue!5] (7.55,0.55) rectangle (13.15,3.50);
    \fill[teal!6] (13.15,0.55) rectangle (17.35,3.50);

    \draw[densely dashed, gray!70] (7.55,0.55) -- (7.55,3.50);
    \draw[densely dashed, gray!70] (13.15,0.55) -- (13.15,3.50);

    \draw[->, thick, black!85] (1.95,0.55) -- (17.95,0.55)
      node[above left=1pt, font=\scriptsize] {scale $r_j$};
    \draw[->, thick, black!85] (1.95,0.55) -- (1.95,3.62);
    \node[anchor=east, font=\scriptsize] at (1.82,3.45) {samples $s_j$};

    \draw[dashed, gray!80!black, semithick] (1.95,3.18) -- (13.15,3.18);
    \node[anchor=west, font=\scriptsize, text=gray!80!black, fill=white, inner sep=1.5pt] at (2.20,3.34)
      {Uniform cell-sampling barrier $\widetilde{\Theta}(\sqrt{n})$~\cite{DriemelM0SW25}};

    \draw[densely dotted, red!55, thick] (7.55,2.22) -- (10.45,3.42);
    \draw[densely dotted, blue!55, thick] (4.65,3.42) -- (7.55,2.22);

    \draw[red!80!black, very thick] (2.45,0.78) -- (7.55,2.22)
      node[pos=0.38, sloped, above=2pt, font=\scriptsize\bfseries] {Point sampling: $\propto \frac{n}{B}\frac{r_j}{A^*}$};

    \draw[blue!80!black, very thick] (7.55,2.22) -- (13.15,0.78)
      node[pos=0.62, sloped, above=2pt, font=\scriptsize\bfseries] {Position sampling: $\propto (A^*/r_j)^{d-1}$};

    \draw[teal!75!black, very thick] (13.15,0.59) -- (16.85,0.59)
      node[midway, above=3pt, font=\scriptsize\bfseries] {Exact: $0$ extra queries};

    \fill[black] (7.55,2.22) circle (2.8pt);
    \draw[dotted, black!75, semithick] (1.95,2.22) -- (7.55,2.22);
    \node[left=3pt, font=\scriptsize\bfseries, text=black!90] at (1.95,2.22) {$n^{\frac{d-1}{2d-1}}$};
    \node[above=5pt, fill=white, draw=black!65, rounded corners=2pt, inner sep=2.2pt, font=\scriptsize] at (7.55,2.28)
      {Peak $M \asymp (n/B)^{(d-1)/d} = B$};

    \node[below=3pt, font=\scriptsize] at (2.45,0.55) {$r_0 = \frac{\eps}{2}$};
    \node[below=2pt, font=\scriptsize\bfseries] at (7.55,0.55) {$r^* \asymp A^*(B/n)^{1/d}$};
    \node[below=3pt, font=\scriptsize] at (13.15,0.55) {$a(r_j) = 2A^*$};
    \node[below=3pt, font=\scriptsize] at (16.55,0.55) {$\sqrt{d}\,\Delta$};
  \end{scope}

\end{tikzpicture}%
}
\caption{Overview of \op{EnumerateAndSample}. \textbf{(a)}~Top-down quadtree enumeration halts at the first level $\ell^*$ (side-length $A^*=2^{\ell^*}$) with $|\mathcal{N}_{\ell^*}|>B$, yielding at most $B$ parent chunks $\calC=\mathcal{N}_{\ell^*+1}$, resolving all coarse scales with $0$ extra queries. \textbf{(b)}~At intermediate scales, positions are restricted to subcells inside chunks $\calC$. \textbf{(c)}~At fine scales, the algorithm switches to uniform point sampling. \textbf{(d)}~The smaller population $\Phi_j = \min\{\Phi_{\mathrm{pos}}(r_j), n\}$ creates a two-sided geometric series peaking at $r^*$. Balancing sample cost with enumeration cost $B\approx (n/B)^{(d-1)/d}$ gives $B = \Theta\big(n^{(d-1)/(2d-1)}\big)$.}
\label{fig:three-regimes}
\end{figure}

\subparagraph*{Step 1: Truncated quadtree descent and the packing certificate.}
Our algorithm first explores the dyadic quadtree top-down from the root $[\Delta]^d$, enumerating the set $\mathcal{N}_\ell$ of non-empty cells level by level using $\op{RangeEmptiness}$ queries until it encounters the first level $\ell^*$ (side-length $A^* = 2^{\ell^*}$) with $|\mathcal{N}_{\ell^*}| > B$. (If no level exceeds $B$, the entire point set is captured at resolution $1$ in $O(B\log\Delta)$ queries and $\MST(P)$ is approximated offline with no further queries.)

Halting at level $\ell^*$ achieves two structural goals simultaneously:
\begin{enumerate}[i)]
\item The parent level $\ell^* + 1$ contains a completely known set of non-empty \emph{chunks} $\calC = \mathcal{N}_{\ell^*+1}$ of side-length $2A^*$ with $|\calC| \le B$, covering all of $P$.
\item Because $|\mathcal{N}_{\ell^*}| > B$, partitioning $G_{\ell^*}$ into $3^d$ residue classes modulo $3$ guarantees at least $|\mathcal{N}_{\ell^*}|/3^d > B/3^d$ non-empty cells pairwise separated by more than $A^*$, which certifies the unconditional lower bound $\MST(P) > B A^* / (4 \cdot 3^d)$ (\cref{lem:packing,lem:sampled}), \emph{without ever computing a preliminary rough estimate of $\MST(P)$}.
\end{enumerate}

\subparagraph*{Step 2: Balancing the three scale regimes.}
Equipped with the chunks $\calC$ and the certificate $\MST(P) = \Omega(B A^*)$, the algorithm processes each scale $r = r_j$ according to one of three regimes (\cref{fig:three-regimes}):
\begin{itemize}
\item \textbf{Coarse scales ($a(r) \ge 2A^*$):} Since $\lambda(r) \ge \ell^* + 1$, the set $\mathcal{N}_{\lambda(r)}$ was enumerated completely before the descent stopped. The algorithm builds $H(r)$ from cell indices and computes $\kappa_H(r)$ \emph{offline with zero additional queries}.
\item \textbf{Intermediate scales ($a(r) \le A^*$, position sampling):} Every non-empty cell of side-length $a(r)$ lies inside one of the $|\calC| \le B$ chunks of side-length $2A^*$. Each chunk partitions into $(2A^*/a(r))^d = O((A^*/r)^d)$ canonical subcells, which we call \emph{positions}, giving $\Phi_{\mathrm{pos}}(r) = |\calC|(2A^*/a(r))^d = O\big(B(A^*/r)^d\big)$ positions in total. Drawing a uniformly random position $\mathfrak{c}$ costs zero queries; if $\mathfrak{c}$ is non-empty, weighting it by $\Phi_{\mathrm{pos}}(r)/|C(\mathfrak{c})|$ (where $|C(\mathfrak{c})|$ is the cell size of its $H(r)$-component) gives expectation $\kappa_H(r)$, since every component $C$ collects total expected weight $\sum_{\mathfrak{c}\in C} (1/\Phi_{\mathrm{pos}}(r))\cdot (\Phi_{\mathrm{pos}}(r)/|C|) = 1$.
\item \textbf{Fine scales ($a(r) \le A^*$, point sampling):} When $r$ is very small, $(A^*/r)^d$ becomes huge and most chunk positions are empty. Instead, we draw a uniformly random point $p \in P$ and weight it by $n/|S_r(p)|$, where $S_r(p)$ is a \emph{proxy component} sandwiched between $p$'s component in $G(r)$ and its component in $G((1+\eps)r)$ (\cref{def:proxy}). Its expectation lies between $\kappa((1+\eps)r)$ and $\kappa(r)$ (\cref{lem:proxy}).
\end{itemize}

In both sampling regimes, a single trial takes values in $[0, \Phi]$ (with $\Phi = \Phi_{\mathrm{pos}}(r)$ for positions and $\Phi = n$ for points) and has mean at most $\kappa(r)$, so its variance is at most $\Phi\,\kappa(r)$. With $s(r)$ trials, the term $\eps r\hat\kappa(r)$ has variance at most $\eps^2 r^2\,\Phi\,\kappa(r)/s(r)$, which is at most a small constant times $\eps^2\MST(P)\cdot\eps r\kappa(r)$ if $s(r) \asymp \Phi r/(\eps\,\MST(P))$. Over the estimated scales, $\sum \eps r\kappa(r) \le \frac{5}{2}\MST(P)$, because the Riemann sum is at most $(1+\eps)\MST(P)$ (\cref{lem:discrete}) and every estimated scale satisfies $r < \MST(P)$ (\cref{lem:sampled}). So these variances add up to at most a small constant times $\eps^2\MST(P)^2$. Substituting our packing certificate $\MST(P) = \Omega(B A^*)$ gives a sample size $s(r) \asymp \Phi r / (\eps B A^*)$ computable purely from known quantities:
\begin{equation}
  s_{\mathrm{pos}}(r) \;=\; O\!\left(\Big(\frac{A^*}{r}\Big)^{d-1}\right)
  \qquad\text{versus}\qquad
  s_{\mathrm{pt}}(r) \;=\; O\!\left(\frac{n}{B}\cdot\frac{r}{A^*}\right).
  \label{eqn:def:pos:pt}
\end{equation}
At every estimated scale, the algorithm picks the smaller population $\Phi_j = \min\{\Phi_{\mathrm{pos}}(r_j), n\}$. Because $\min\{\alpha, \beta\} \le \alpha^{1/d}\beta^{1-1/d}$, the two curves meet at the crossover scale $r^* \asymp A^*(B/n)^{1/d}$, where both require $O\big((n/B)^{(d-1)/d}\big)$ samples, and decay geometrically away from $r^*$ in both directions (\cref{fig:three-regimes}(d)). Balancing this peak sampling cost $(n/B)^{(d-1)/d}$ against the $O(B\log\Delta)$ enumeration cost sets
\[
  B \;=\; \Big(\frac{n}{B}\Big)^{(d-1)/d} \quad\Longleftrightarrow\quad B \;=\; n^{(d-1)/(2d-1)}.
\]
Notice why earlier approaches hit an inherent limitation at $\sqrt{n}$: enumerating directly at one single target resolution omits the intermediate chunk-position regime, but this requires $B$ to balance directly against $n/B$ at $\sqrt{n}$.

\subparagraph*{Unifying the counting and sampling models via random stopping and three primitives.}
Computing $1/|C(\mathfrak{c})|$ or $1/|S_r(p)|$ exactly could visit $\Omega(n)$ cells or points when a component is giant. Following Chazelle, Rubinfeld, and Trevisan~\cite{DBLP:journals/siamcomp/ChazelleRT05} (\cref{lem:stopping}), we replace each reciprocal $1/|A|$ by a $\{0,1\}$-valued unbiased estimator that draws an integer threshold $W = \lfloor 1/U \rfloor$ ($U \sim \mathrm{Uniform}(0,1]$, so $\Pr[W \ge k] = 1/k$) and reveals elements of $A$ in batches, aborting as soon as more than $W$ elements appear; this inspects only $O(\log |A|) = O(d\log\Delta)$ batches in expectation.

Remarkably, the quadtree descent, chunk-position sampling, and breadth-first search over $H(r)$ only ever test canonical cells for \emph{emptiness}. Point counts are helpful solely for (i)~drawing a uniformly random point of $P$ and (ii)~counting the points inside each visited cell of $H(r)$. We therefore formulate the entire algorithm in \cref{sec:alg} against just three clean primitives:
\begin{enumerate}[a)]
\item $\op{RangeEmptiness}(\mathfrak{c})$, which reports whether $P \cap \mathfrak{c} = \emptyset$;
\item $\op{SamplePoint}()$, which returns a uniformly random point of $P$; and
\item $\op{InverseProxySize}(r, p)$, which returns an unbiased estimate in $[0,1]$ of $1/|S_r(p)|$ for a proxy component $S_r(p)$ of $p$.
\end{enumerate}
\Cref{sec:analysis} analyzes accuracy and primitive call counts purely from these specifications (\cref{thm:accuracy,thm:calls}), and \cref{sec:primitives} implements them in both models. Note that the counting model can generically simulate the sampling model with $O(2^d L)$ overhead: $\Count(\text{root})$ gives $n$, $\Count(\mathfrak{c})=0$ answers $\Empty(\mathfrak{c})$, and proportional root-to-leaf descent answers $\Samp()$ in $2^d L$ queries (which also transfers any counting-model lower bound to the sampling model up to a $2^d L$ factor). Implementing $\op{InverseProxySize}$ natively in the counting model is nonetheless slightly faster, because a single $\Count(\mathfrak{c}')$ query reveals all points of a visited cell as one batch, saving a $\log\Delta$ factor per sample relative to the lazy depth-first emptiness listing used in the sampling model (\cref{lem:counting,lem:sampling}). 

\subparagraph*{Lower bound.} \cref{sec:lowerbound} presents our lower bound of $\Omega(n^{(d-1)/(2d-1)})$ queries (for both models), for every constant $d\geq 2$, and constant approximation factor $c\geq 1$, which matches the main dependence on $n$ in our upper bound of \Cref{thm:main-intro} up to polylogarithmic terms for any constant $d\geq 2,\eps>0$.

Our construction is similar to the lower bound instance of \cite{DriemelM0SW25}, using a diagonal gadget whose MST is a simple and very cheap line graph. It is contrasted with an expensive gadget, where points are allocated according to a packing that yields a large minimum pairwise Euclidean distance between any pair of points, so their MST connection costs are expensive, which we generalize to arbitrary dimensions $d\geq 2$.

The idea is now, that any randomized algorithm requires many range queries to distinguish between a cheap instance $P_0$ carrying only cheap diagonal gadgets, and an expensive instance $P_j$, where all except gadget $j$ are cheap and gadget $j$ is expensive.

A crucial observation and major challenge arises in generalizing this construction to $d\geq 3$ dimensions. Namely, if gadgets are arranged in an axis-aligned grid in higher dimensions, a single query can gain information on a large number of gadgets simultaneously by cutting the cubic gadgets with its corners. Our construction thus uses modular arithmetic over a prime field, in such a way that $1$-dimensional marginals are always uniform and thus indistinguishable by the contained counts. However, the distribution between the cheap and expensive gadgets differs in any higher dimensional marginals and are again distinguishable even when gadgets are cut in only two dimensions by a query.

To circumvent this problem, the main new ingredient is where the gadgets are located. Instead of arranging gadgets in an axis-aligned pattern, in our construction they lie on a suitably sheared integer lattice. This scatters the gadgets across the domain and allows us to prove that a single orthogonal range count query can inspect only a small number of roughly $O(d^2)$ gadgets at the same time, implying many queries are necessary.

\subsection{Related Work}

\subparagraph*{Sublinear MST in graphs, metrics, and Euclidean spaces.}
Chazelle, Rubinfeld, and Trevisan~\cite{DBLP:journals/siamcomp/ChazelleRT05} pioneered sublinear MST estimation by showing that for a graph of bounded average degree $d_{\mathrm{avg}}$ with integer edge weights in $\{1,\dots,W\}$, the MST weight can be $(1\pm\eps)$-approximated in $\Otil(d_{\mathrm{avg}} W / \eps^2)$ time by estimating connected-component counts across weight thresholds. Czumaj and Sohler~\cite{CzumajS09} extended this framework to arbitrary $n$-point metric spaces in the distance-query model in $\Otil(n/\eps^{O(1)})$ time. For Euclidean point sets $P \subset \R^d$, Czumaj et al.~\cite{czumaj2003sublinear,CzumajEFMNRS05} obtained an $\Otil(\sqrt{n}\cdot\mathrm{poly}(1/\eps))$-query $(1\pm\eps)$-approximation assuming access to a minimal bounding cube, orthogonal range-emptiness queries, uniform random sampling, and approximate nearest-neighbor queries in directional cones; they also proved that 
in the plane, every \emph{deterministic} algorithm that makes $O(\sqrt{n})$ orthogonal range-emptiness queries has approximation factor $\Omega(n^{1/4})$.
Our sampling model retains only canonical emptiness queries and uniform point sampling, dispensing with cone queries altogether, while improving the query complexity to $\Otil(n^{(d-1)/(2d-1)})$. Using uniform random samples alone (without spatial queries), 
Chazelle, Liu, and Magen~\cite{DBLP:journals/siamcomp/ChazelleLM05} developed $\Otil(\sqrt{n})$-time sublinear geometric algorithms for intersection detection, point location and ray shooting problems, on inputs stored with random access.

\subparagraph*{Geometric range-oracle, streaming, and range-query models.}
Orthogonal range-oracle models for sublinear geometric property testing and optimization were introduced by Czumaj and Sohler~\cite{CzumajS01}. These were studied for Euclidean facility location in the plane by Monemizadeh~\cite{monemizadeh2023facility}, and investigated for planar Euclidean MST estimation by Driemel et al.~\cite{DriemelM0SW25}. A closely related body of work estimates the Euclidean MST weight in dynamic geometric data streams~\cite{ChenCJLW23,FrahlingIS05,Indyk04}. 
Frahling, Indyk and Sohler~\cite{FrahlingIS05} gave a $(1\pm\eps)$-approximation in the low-dimensional case. In high dimensions, Chen, Cohen-Addad, Jayaram, Levi, and Waingarten~\cite{ChenCJLW23} gave a constant factor approximation, and showed that one pass needs $\Omega(\sqrt{n})$ space for any factor below $1.1$.
Another complementary line of research in computational geometry preprocesses a static point set $P$ into a compact data structure so that the MST weight or clustering cost of $P \cap Q$ for an arbitrary query range $Q$ can be approximated rapidly at query time~\cite{AbrahamsenBBMM17,AryaMP15,OhA18}.

\section{Preliminaries}
\label{sec:prelim}

\subsection{Access models}
\label{sec:accessmodels}

Let $P$ be a set of $n \ge 1$ points in the discrete grid $[\Delta]^d = \{0,\dots,\Delta-1\}^d$, where $d \ge 1$ is constant and $\Delta = 2^L$ with $L \ge 1$ (if $\Delta = 1$, then $|P|=1$ and $\MST(P)=0$ trivially).

For each level $\ell \in \{0,\dots,L\}$, let $G_\ell$ denote the partition of $[\Delta]^d$ into dyadic cubes of side-length $2^\ell$, and call the cells in $\bigcup_{\ell=0}^L G_\ell$ the \emph{canonical cells}. 
The cells of $G_\ell$ are the half-open cubes $\prod_{i=1}^d[k_i2^\ell,(k_i+1)2^\ell)$ with integers $0\le k_i<2^{L-\ell}$, and we call $\mathrm{id}(\mathfrak{c})=(k_1,\dots,k_d)$ the \emph{index} of such a cell $\mathfrak{c}$. A cell is identified with the set of lattice points it contains, so a cell of side-length $1$ contains exactly one lattice point. For cells $\mathfrak{c},\mathfrak{c}'$ we write $\dist(\mathfrak{c},\mathfrak{c}')$ for the infimum of the Euclidean distances between a point of $\mathfrak{c}$ and a point of $\mathfrak{c}'$. 

The algorithm has no direct access to $P$ and interacts with it through one of two interfaces:
\begin{itemize}
\item \textbf{Counting model:} For any canonical cell $\mathfrak{c}$, a query $\Count(\mathfrak{c})$ returns $|P \cap \mathfrak{c}|$.
\item \textbf{Sampling model:} The cardinality $n = |P|$ is known, a query $\Empty(\mathfrak{c})$ reports whether $P \cap \mathfrak{c} = \emptyset$ for any canonical cell $\mathfrak{c}$, and a query $\Samp()$ returns a uniformly random point of $P$, drawn independently of all previous queries.
\end{itemize}
Every invocation of $\Count$, $\Empty$, or $\Samp$ counts as one \emph{query}, and queries may be chosen adaptively. Note that restricting our upper bounds to \emph{canonical dyadic cells} makes them even stronger, whereas our lower bounds hold against algorithms permitted \emph{arbitrary axis-aligned box} queries.

\begin{definition}
For a cell $\mathfrak{c}$, let $n(\mathfrak{c}) = |P \cap \mathfrak{c}|$ be the number of points in $\mathfrak{c}$.  
For a set $C$ of cells, let $n(C) = \sum_{\mathfrak{c} \in C} n(\mathfrak{c})$. A cell $\mathfrak{c}$ is \emph{non-empty} if it contains at least one point, i.e., $n(\mathfrak{c}) > 0$. We denote by $\mathcal{N}_\ell$ the set of non-empty cells of $G_\ell$.
\end{definition}

\subsection{Component counts and the integral formula}

For $r\ge0$ let $G(r)$ be the graph on $P$ with an edge between two points at distance at most $r$, and let $\kappa(r)$ be its number of connected components. Then $\kappa$ is non-increasing, $\kappa(r)\le n$ for every $r$, with equality for $r<1$, and $\kappa(r)=1$ for $r\ge\sqrt d\,\Delta$. For a point $p$ of $P$ let $C_r(p)$ be the set of the points of $P$ in the component of $G(r)$ containing $p$. The points of one component contribute $1$ in total to $\sum_{p\in P}1/|C_r(p)|$, so
\begin{equation}
\label{eq:kappa-sum}
  \sum_{p\in P}\frac1{|C_r(p)|}=\kappa(r).
\end{equation}

\begin{restatable}[Integral formula]{lemma}{rsIntegral}
\label{lem:integral}
$\MST(P)=\int_0^\infty(\kappa(r)-1)\,dr$. Consequently $\kappa(r)\le1+\MST(P)/r$ for every $r>0$.
\end{restatable}

\begin{proof}
By Kruskal's algorithm, for every $r$ the MST edges of length at most $r$ form a spanning forest of $G(r)$, so exactly $\kappa(r)-1$ MST edges are longer than $r$. Hence $\MST=\sum_e|e|=\sum_e\int_0^\infty\mathbf 1[|e|>r]\,dr=\int_0^\infty(\kappa(r)-1)\,dr$. Since $\kappa$ is non-increasing, $\MST\ge\int_0^r(\kappa(t)-1)\,dt\ge r(\kappa(r)-1)$.
\end{proof}

\subparagraph*{Geometric scales.}
Fix $\eps\in(0,1/4]$. Let $r_0=\eps/2$, and call every $r\ge r_0$ a \emph{scale}. The algorithm uses the scales $r_j=r_0(1+\eps)^j$ for $j=0,\dots,J-1$, where $J=\lceil\log_{1+\eps}(\sqrt d\,\Delta/r_0)\rceil+1$, so $J=O(\eps^{-1}\log(d\Delta/\eps))$. Moreover,
\begin{equation}
\label{eq:r0}
  r_0\,(n-1)\;\le\;\frac\eps2\MST(P).
\end{equation}
Indeed, $\kappa=n$ on $[0,1)$ gives $\MST(P)\ge n-1$ by Lemma~\ref{lem:integral}. For a function $k$ on scales write
\[
  U[k]\;=\;\sum_{j=0}^{J-1}\eps r_j\big(k(r_j)-1\big).
\]
Note $r_{J-1}\ge\sqrt d\,\Delta$, so $\kappa(r_{J-1})=1$.

\begin{restatable}[Discretization]{lemma}{rsDiscrete}
\label{lem:discrete}
Let $k$ be a function on scales with $\kappa(r_{j+1})\le k(r_j)\le\kappa(r_j)$ for $j=0,\dots,J-1$, where $r_J=(1+\eps)r_{J-1}$; for instance $k=\kappa$. Then
\[
  \Big(1-\frac{3\eps}2\Big)\MST(P)\;\le\;U[k]\;\le\;(1+\eps)\MST(P).
\]
\end{restatable}

\begin{proof}
Let $S_\downarrow=\sum_{j=0}^{J-1}\eps r_j(\kappa(r_{j+1})-1)$. Term by term $S_\downarrow\le U[k]\le U[\kappa]$, so it suffices to show $S_\downarrow\ge(1-3\eps/2)\MST$ and $U[\kappa]\le(1+\eps)\MST$. On $[r_j,r_{j+1})$, an interval of length $\eps r_j$, the integrand $\kappa-1$ lies between $\kappa(r_{j+1})-1$ and $\kappa(r_j)-1$, and it vanishes beyond $r_{J-1}$. So $S_\downarrow\le I\le U[\kappa]$, where $I=\int_{r_0}^\infty(\kappa-1)$. Since $\kappa$ is non-increasing and at most $n$, Lemma~\ref{lem:integral} gives $\MST-r_0(n-1)\le I\le\MST-r_0(\kappa(r_0)-1)$. Split off the term $j=0$ of $U[\kappa]$, which is $\eps r_0(\kappa(r_0)-1)$, and use $r_j=(1+\eps)r_{j-1}$ for $j\ge1$ to get $U[\kappa]=\eps r_0(\kappa(r_0)-1)+(1+\eps)S_\downarrow$. Hence
\[
  U[\kappa]\le\eps r_0(\kappa(r_0)-1)+(1+\eps)I\le(1+\eps)\MST-r_0(\kappa(r_0)-1)\le(1+\eps)\MST
\]
and, by \eqref{eq:r0},
\[
  S_\downarrow\ge\frac{I-\eps r_0(n-1)}{1+\eps}\ge\frac{\MST}{1+\eps}-r_0(n-1)\ge\Big(1-\frac{3\eps}2\Big)\MST.\qedhere
\]
\end{proof}

\subsection{The cell graph and proxy components}

For a scale $r$ let $a(r)$ be the largest power of two that is at most $\max\{1,\eps r/(2\sqrt d)\}$, and $\lambda(r)=\log_2a(r)$. In all cases,
\begin{equation}
\label{eq:a-lower}
  a(r)\;\ge\;\frac{\eps r}{4\sqrt d},\qquad\text{equivalently}\qquad r\;\le\;\frac{4\sqrt d\,a(r)}{\eps}.
\end{equation}
Since $J-1<\log_{1+\eps}(\sqrt d\,\Delta/r_0)+1$, we have $r_{J-1}<(1+\eps)\sqrt d\,\Delta$, and since $\eps(1+\eps)/2<1$, every scale $r_j$ satisfies $a(r_j)\le\Delta$, that is, $\lambda(r_j)\le L$. 

Since the algorithm can only query canonical cells, at scale $r$ it works with the non-empty cells of side-length $a(r)$ instead of the points; two points in the same such cell are at distance at most $\eps r/2$.
\begin{definition}[$r$-Neighborhood graph]
For a scale $r$ with $a(r)\le\Delta$, let $H(r)$ be the graph on $\mathcal{N}_{\lambda(r)}$ with an edge between $\mathfrak{c}$ and $\mathfrak{c}'$ when $\dist(\mathfrak{c},\mathfrak{c}')\le r$, and let $\kappa_H(r)$ be its number of components.    
\end{definition}

Replacing points by cells changes distances by at most $\eps r$, so the number of components of $H(r)$ lies between the numbers of components of $G$ at the scales $(1+\eps)r$ and $r$.
\begin{restatable}{lemma}{rsSandwich}
\label{lem:sandwich}
For every scale $r$ with $a(r)\le\Delta$, $\kappa((1+\eps)r)\le\kappa_H(r)\le\kappa(r)$. 
\end{restatable}

\begin{proof}
If $a(r)=1$ each cell is a single lattice point, so $H(r)=G(r)$ and $\kappa((1+\eps)r)\le\kappa_H(r)=\kappa(r)$ since $\kappa$ is non-increasing; otherwise $2\le a(r)\le\eps r/(2\sqrt d)$. So let $a(r)\le\eps r/(2\sqrt d)$. Two points at distance at most $r$ lie in cells at distance at most $r$, so each component of $G(r)$ lies inside one component of $H(r)$ and $\kappa_H(r)\le\kappa(r)$. Two points in one cell are at distance at most $\sqrt d\,a(r)\le r$, and two points in adjacent cells of $H(r)$ are at distance at most $r+2\sqrt d\,a(r)\le(1+\eps)r$. So each component of $H(r)$ lies inside one component of $G((1+\eps)r)$, and $\kappa_H(r)\ge\kappa((1+\eps)r)$.
\end{proof}

To estimate the number of components by sampling points, we need, for a sampled point $p$, the size of its component in $G(r)$. Since this size is hard to estimate exactly, we rely on the following definition that allows us to estimate sizes of sets of points between components at the scales $r$ and $(1+\eps)r$.
\begin{definition}[Proxy component]
\label{def:proxy}
A \emph{proxy component} of a point $p$ of $P$ at scale $r$ is a set $S$ of points of $P$ with $C_r(p)\subseteq S\subseteq C_{(1+\eps)r}(p)$.
\end{definition}

Proxy components can replace exact components in Eq.~\eqref{eq:kappa-sum}, at the cost of the same change of scale from $r$ to $(1+\eps)r$ as in \cref{lem:sandwich}.
\begin{restatable}{lemma}{rsProxy}
\label{lem:proxy}
If $S(p)$ is a proxy component of $p$ at scale $r$ for every point $p$ of $P$, then $\kappa((1+\eps)r)\le\sum_{p\in P}1/|S(p)|\le\kappa(r)$.
\end{restatable}

\begin{proof}
This follows from $|C_r(p)|\le|S(p)|\le|C_{(1+\eps)r}(p)|$ for every $p\in P$ and \eqref{eq:kappa-sum} at $r$ and at $(1+\eps)r$.
\end{proof}

Our implementations of the primitives use one specific proxy component, which can be found by searching $H(r)$ from the cell that contains the point. 
For a scale $r$ with $a(r)\le\Delta$ and a point $p$ of $P$, the \emph{cell component} $S^H_r(p)$ of $p$ is the set of points of $P$ in the cells of the component of $H(r)$ that contains the cell of side-length $a(r)$ containing $p$.

\begin{restatable}[Cell components]{lemma}{rsCellProxy}
\label{lem:cell-proxy}
For every scale $r$ with $a(r)\le\Delta$, the cell component $S^H_r(p)$ of every point $p$ of $P$ is a proxy component of $p$ at scale $r$, and $\sum_{p\in P}1/|S^H_r(p)|=\kappa_H(r)$.
\end{restatable}

\begin{proof}
The proof of \cref{lem:sandwich} shows that each component of $G(r)$ lies inside one component of $H(r)$, which gives $C_r(p)\subseteq S^H_r(p)$, and that each component of $H(r)$ lies inside one component of $G((1+\eps)r)$, which gives $S^H_r(p)\subseteq C_{(1+\eps)r}(p)$. The points in the cells of one component of $H(r)$ contribute $1$ in total to $\sum_p1/|S^H_r(p)|$.
\end{proof}

\subsection{Packing}
Many non-empty cells at one level force a heavy minimum spanning tree: the next lemma bounds the number of non-empty cells of side-length $2^\ell$ in terms of $\MST(P)/2^\ell$, and \cref{lem:sampled} uses it to turn the stopping condition of the enumeration into a lower bound on $\MST(P)$.
\begin{restatable}[Packing]{lemma}{rsPacking}
\label{lem:packing}
For every $\ell\in\{0,\dots,L\}$,
\[
  |\mathcal{N}_\ell|\;\le\;3^d\Big(1+\frac{\MST(P)}{2^{\ell-1}}\Big).
\]
\end{restatable}

\begin{proof}
 Let $S$ be a set of points of $P$, pairwise at distance at least $2^{\ell}$. Then $\MST(S)\ge(|S|-1)2^{\ell}$, and 

\[
 (|S|-1)\cdot 2^{\ell} \leq \MST(S) \leq 2\cdot \mathrm{Steiner}(S) \leq 2\cdot \MST(P),
\]
where $\mathrm{Steiner}(S)$
denotes the cost of the minimum Steiner tree of $S$ and the last inequality holds because an MST of $P$ is a Steiner tree of $S$. Hence, 
\begin{equation}
\label{ineq:mst}
    |S|\leq 1+\frac{2\cdot \MST(P)}{2^{\ell}}.
\end{equation}
Now, we assign to each cell $\mathfrak{c}$ of side-length $2^{\ell}$ a vector of residues $\phi(\mathfrak{c})$ of its index vector modulo $3$, i.e., $\phi(\mathfrak{c})=\left(\mathrm{id}(\mathfrak{c})_1 \mod 3,\ldots, \mathrm{id}(\mathfrak{c})_d \mod 3 \right)$. Obviously, $\phi(\mathfrak{c})\in [3]^d$, and any two distinct cells $\mathfrak{c}$, $\mathfrak{c}'$ such that $ \phi(\mathfrak{c}) =  \phi(\mathfrak{c}')$,  
must satisfy $\|\mathrm{id}(\mathfrak{c})-\mathrm{id}(\mathfrak{c}') \|_{\infty}\geq 3$. In words, the two cells $\mathfrak{c}$, $\mathfrak{c}'$ 
must differ by at least $3$ in some index, so in that coordinate every point of one cell is at least $2^{\ell+1}$ away from every point of the other. Hence, points of $P$ in two distinct cells $\mathfrak{c}$, $\mathfrak{c}'$, with $ \phi(\mathfrak{c}) =  \phi(\mathfrak{c}')$ 
are at distance at least $2^{\ell+1}>2^{\ell}$. 
Now, let $C$ be the set of non-empty cells with maximum cardinality among the sets of non-empty cells with the same image under $\phi$. We have that $|C| \geq |\mathcal{N}_\ell|/3^d$. We pick a set of points $S$ by picking one arbitrary point from each cell of $C$. Hence,  $|S|\geq |\mathcal{N}_\ell|/3^d$ and $S$ contains points pairwise at distance at least $2^{\ell}$. By \Cref{ineq:mst}, 
\[\frac{|\mathcal{N}_\ell|}{3^d} \leq |S| \le 1+ \frac{\MST(P)}{2^{\ell-1}}.\]
\end{proof}

\subsection{Random stopping estimator}

To estimate the reciprocal size $1/|A|$ of a component $A$ without fully traversing large components, we use the heavy-tailed random stopping trick of Chazelle, Rubinfeld, and Trevisan~\cite{DBLP:journals/siamcomp/ChazelleRT05}. Suppose we draw a random threshold $W = \lfloor 1/U \rfloor$ with $U \sim \mathrm{Uniform}(0,1]$, which satisfies $\Pr[W \ge k] = \Pr[U \le 1/k] = 1/k$ for every integer $k \ge 1$. If a search uncovers the elements of $A$ in non-empty batches and halts with output $0$ the moment more than $W$ elements have been uncovered (and outputs $1$ otherwise), then it outputs $1$ if and only if $|A| \le W$ (an event of exact probability $1/|A|$), while the harmonic tail of $W$ caps the expected number of uncovered batches at $O(\log b)$.

\begin{restatable}[Random stopping]{lemma}{rsStopping}
\label{lem:stopping}
Let $A$ be a finite non-empty set whose elements a procedure reveals in $b \ge 1$ non-empty batches in a fixed order. Draw $U \sim \mathrm{Uniform}(0,1]$ independently and set $W = \lfloor 1/U \rfloor$. Run the procedure until either strictly more than $W$ elements have been revealed (in which case set $Z = 0$), or all $b$ batches have been revealed with at most $W$ elements in total (in which case set $Z = 1$). Then $\Pr[Z = 1] = 1/|A|$, the procedure reveals at most $\min\{b, W + 1\}$ batches, and $\mathbb{E}[\min\{b, W + 1\}] \le 2 + \ln b$.
\end{restatable}

\begin{proof}
If $|A|\le W$, all batches are revealed and $Z=1$. If $|A|>W$, more than $W$ elements are revealed at the latest with the last batch, and $Z=0$. Each batch has at least one element, so the procedure stops after at most $W+1$ batches. Finally, 
\[
  \mathbb E[\min\{b,W+1\}]=\sum_{k=1}^b\Pr[W+1\ge k]=1+\sum_{k=1}^{b-1}\frac1k\le2+\ln b.\qedhere
\]
\end{proof}

\section{The algorithm}
\label{sec:alg}

\subparagraph*{Parameters and primitives.}
\Cref{alg:main} is given $\eps$ and $n$ as parameters. In the sampling model $n$ is known, while in the counting model it costs one query $\Count([\Delta]^d)$ to obtain it.
Set
\[
  B=\Big\lceil\max\Big\{n^{\frac{d-1}{2d-1}},\;\frac{16\cdot3^d\sqrt d}{\eps}\Big\}\Big\rceil.
\]
As in \cref{sec:prelim}, the algorithm uses the $J$ scales $r_j=r_0(1+\eps)^j$, $j=0,\dots,J-1$.
Throughout \cref{sec:alg,sec:analysis}, the algorithm accesses $P$ exclusively through three abstract primitives, implemented for both models in \cref{sec:primitives}:
\begin{itemize}
\item $\op{RangeEmptiness}(\mathfrak{c})$ reports whether a canonical cell $\mathfrak{c}$ is empty, i.e.,
whether $P\cap \mathfrak{c}=\emptyset$. 
\item $\op{SamplePoint}()$ returns a uniformly random point of $P$: each of the $n$ points of $P$ with probability $1/n$.
\item For a scale $r$ and a point $p$ of $P$, $\op{InverseProxySize}(r,p)$ returns a random number $Z\in[0,1]$ with $\mathbb E[Z]=1/|S_r(p)|$, where $S_r(p)$ is a proxy component of $p$ at scale $r$ (\cref{def:proxy}), chosen by the implementation and depending only on $P$, $r$ and $p$.
\end{itemize}
Each call of \op{SamplePoint} or \op{InverseProxySize} uses randomness independent of all previous calls.

\subparagraph*{Searching the cells of a component of \texorpdfstring{$H(r)$}{Hr}.}
For a scale $r$ and a non-empty cell $\mathfrak{c}$ of side-length $a=a(r)$, the procedure $\op{ComponentSearch}(r,\mathfrak{c})$ runs breadth-first search in $H(r)$ from $\mathfrak{c}$ and reports the cells of the component $C(\mathfrak{c})$ of $H(r)$ that contains $\mathfrak{c}$ one at a time, as it finds them. Thus $C(\mathfrak{c})$ is a set of cells of side-length $a$, and the points of $P$ in its cells form the cell component $S^H_r(p)$ of every point $p$ in $\mathfrak{c}$. The candidate neighbors of a cell are the cells of side-length $a$ whose index differs by at most $\lceil r/a\rceil+1$ in every coordinate; we check each cell at distance at most $r$ with one call to \op{RangeEmptiness}. By \eqref{eq:a-lower} there are at most
\[
  \nu=\Big(\frac{8\sqrt d}{\eps}+5\Big)^d
\]
candidates per cell. \op{ComponentSearch} expands only cells that it has found, so if it is stopped after finding $k$ cells, it has made at most $\nu k$ calls to \op{RangeEmptiness}.

\subparagraph*{The two single-sample estimators and main algorithm}
\Cref{alg:main} enumerates the quadtree down to a level $\ell^*$, with cells of side-length $A^*=2^{\ell^*}$, and calls the set $\calC$ of non-empty cells of side-length $2A^*$ the \emph{chunks}. At a scale $r$ with $a(r)\le A^*$, each chunk contains exactly $(2A^*/a(r))^d$ cells of side-length $a(r)$, its \emph{positions}. They are known without queries, and every non-empty cell of side-length $a(r)$ is a position of exactly one chunk. \op{PositionEstimate} (\cref{alg:position}) draws a uniformly random position and returns the number of positions times an unbiased estimate of the inverse number of cells of its component, obtained with the stopping rule of Lemma~\ref{lem:stopping}. \op{PointEstimate}  (\cref{alg:point}) draws a uniformly random point and returns $n$ times an unbiased estimate of the inverse size of its proxy component. Both have expectation between $\kappa((1+\eps)r)$ and $\kappa(r)$ (Lemmas~\ref{lem:position} and \ref{lem:point}).

\begin{algorithm}[ht]
\caption{\op{PositionEstimate}$(r)$: one sample, given the set $\calC$ of chunks}
\label{alg:position}
\begin{algorithmic}[1]
\State $\mathfrak{c}\gets$ a uniformly random position of a uniformly random chunk \Comment{no queries}
\If{$\op{RangeEmptiness}(\mathfrak{c})$} \Return $0$ \EndIf
\State $W\gets\lfloor1/U\rfloor$ with $U$ uniform in $(0,1]$ \Comment{$\Pr[W\ge k]=1/k$ for every integer $k\ge1$}
\State run $\op{ComponentSearch}(r,\mathfrak{c})$ until $W+1$ cells, $\mathfrak{c}$ included, or all cells of $C(\mathfrak{c})$ are found
\If{the search found $W+1$ cells} \Return $0$ \Comment{$|C(\mathfrak{c})|>W$} \EndIf
\State \Return $|\calC|(2A^*/a(r))^d$ \Comment{$|C(\mathfrak{c})|\le W$}
\end{algorithmic}
\end{algorithm}

\begin{algorithm}[ht]
\caption{\op{PointEstimate}$(r)$: one sample}
\label{alg:point}
\begin{algorithmic}[1]
\State $p\gets\op{SamplePoint}()$
\State \Return $n\cdot\op{InverseProxySize}(r,p)$
\end{algorithmic}
\end{algorithm}

\begin{algorithm}[ht]
\caption{\op{EnumerateAndSample}$(\eps,n)$}
\label{alg:main}
\begin{algorithmic}[1]
\State set $B$ as above;\quad $\mathcal{N}_L\gets\{\text{root}\}$;\quad $\ell^*\gets\bot$
\For{$\ell=L-1$ \textbf{down to} $0$} \Comment{enumeration}
  \State $\mathcal{N}_\ell\gets\{\mathfrak{c}\in\child(\mathcal{N}_{\ell+1}):\textbf{not}\ \op{RangeEmptiness}(\mathfrak{c})\}$
  \If{$|\mathcal{N}_\ell|>B$} $\ell^*\gets\ell$; \textbf{break} \EndIf
\EndFor
\If{$\ell^*=\bot$} \Return $U[\kappa_H]$ computed from $\mathcal{N}_0,\dots,\mathcal{N}_L$ \Comment{no further queries}
\EndIf
\State $A^*\gets2^{\ell^*}$
\State $\calC\gets\mathcal{N}_{\ell^*+1}$ \Comment{the chunks}
\For{$j=0,\dots,J-1$}
  \If{$a(r_j)\ge2A^*$} \Comment{exact scale}
    \State $\hat\kappa_j\gets\kappa_H(r_j)$, computed from $\mathcal{N}_{\lambda(r_j)}$
  \Else \Comment{estimated scale}
    \State $\Phi_j\gets\min\{|\calC|(2A^*/a(r_j))^d,\,n\}$
    \State $s_j\gets\lceil320\cdot3^d\,\Phi_jr_j/(\eps BA^*)\rceil$
    \If{$\Phi_j<n$}
    \State $X_1,\dots,X_{s_j}\gets$ the outputs of $s_j$ independent runs of \op{PositionEstimate}$(r_j)$ \Else \State $X_1,\dots,X_{s_j}\gets$ the outputs of $s_j$ independent runs of \op{PointEstimate}$(r_j)$ 
    \EndIf
    \State $\hat\kappa_j\gets\frac1{s_j}\sum_{i=1}^{s_j}X_i$
  \EndIf
\EndFor
\State \Return $\hat U=\sum_{j=0}^{J-1}\eps r_j(\hat\kappa_j-1)$
\end{algorithmic}
\end{algorithm}

We call a scale $j$ \emph{exact} if $a(r_j)\ge2A^*$ and \emph{estimated} otherwise, that is, if $a(r_j)\le A^*$. Runs at different estimated scales are independent as well. The sample sizes depend only on quantities known to the algorithm; it never needs an estimate of $\MST(P)$.

\section{Analysis}
\label{sec:analysis}

If $\ell^*=\bot$, every level has at most $B$ non-empty cells, the output is $U[\kappa_H]$ exactly, and the enumeration made at most $2^dB(L+1)$ calls to \op{RangeEmptiness}; by Lemma~\ref{lem:sandwich}, $k=\kappa_H$ satisfies the hypothesis of Lemma~\ref{lem:discrete}, which gives the accuracy. From now on, assume $\ell^*\ne\bot$.

\subsection{The packing certificate and exact scales}

We first collect the guarantees of the enumeration when it stops at level $\ell^*$: a bounded number of chunks (non-empty cells at that level), a lower bound on $\MST(P)$ that the algorithm can compute, and the exact values of $\kappa_H$ at the coarse scales.

\begin{restatable}{lemma}{rsSampled}

\label{lem:sampled}
It holds that:
\begin{enumerate}[i)]
\item The set of chunks satisfies $|\calC|\le B$, and $\MST(P)>BA^*/(4\cdot3^d)\ge4\sqrt d\,A^*/\eps$.
\item Every estimated scale satisfies $r_j<\MST(P)$.
\item At every exact scale $j$, \cref{alg:main} computes $\hat\kappa_j=\kappa_H(r_j)$ without calls to the primitives.
\end{enumerate}
\end{restatable}

\begin{proof}
\begin{enumerate}[i)]
    \item The enumeration stops at level $\ell^{\ast}$ which is the first level that satisfies $|\mathcal{N}_{\ell^{\ast}}|>B$. 
    Since it did not stop at level $\ell^*+1$, it must be that $|\calC| = |\mathcal{N}_{{\ell}^{\ast}+1}|\le B$.  
    By \cref{lem:packing}, 
    \[\MST(P)\ge \left(\frac{|\mathcal{N}_{\ell^*}|}{3^d}-1 \right)\, \frac{A^*}{2}>\left(\frac{B}{3^d}-1\right)\,\frac{A^*}{2}\ge \frac{BA^*}{4\cdot3^d},\] 
    using $B\ge2\cdot3^d$. Finally, $B\ge16\cdot3^d\sqrt d/\eps$ gives the last inequality in the claim i). 

    \item By \cref{eq:a-lower}, and the claim i) of this Lemma, we have
    \[r_j\le \frac{4\sqrt d\,a(r_j)}{\eps}\le\frac{4\sqrt dA^*}{\eps}<\MST(P).\]

    \item If $a(r_j)\ge2A^*$ then $\ell^*+1\le\lambda(r_j)\le L$, so the enumeration computed $\mathcal{N}_{\lambda(r_j)}$ completely before it stopped at level $\ell^*$. 
    Two cells of $\mathcal{N}_{\lambda(r_j)}$ are adjacent in $H(r_j)$ when their distance is at most $r_j$, which depends only on their indices. Thus, \cref{alg:main} computes $H(r_j)$ and its number of components $\kappa_H(r_j)$ without calls to the primitives.
\end{enumerate}
\end{proof}

\subsection{The two estimators}
For each of the two estimators, the accuracy analysis needs its expectation and a bound on its second moment; we start with sampling positions.
\begin{restatable}[Position sampling]{lemma}{rsPosition}
\label{lem:position}
Let $j$ be an estimated scale, $\Phi=|\calC|(2A^*/a(r_j))^d$, and $X$ the output of \op{PositionEstimate}$(r_j)$. Then $X\in\{0,\Phi\}$, $\mathbb E[X]=\kappa_H(r_j)$ and $\mathbb E[X^2]=\Phi\,\kappa_H(r_j)$. Moreover, a run of \op{PositionEstimate}$(r_j)$ makes at most 
\[
O\left(\frac{\sqrt{d}}{\eps}\right)^d \cdot \log \Delta
\]
calls to \op{RangeEmptiness} in expectation, given everything before it.
\end{restatable}

\begin{proof}
We use for simplicity $a=a(r_j)\le A^*$.
Each one of the $|\calC|$ chunks, has $(2A^*/a)^d$ cells of side-length $a$.
Hence, a cell $\mathfrak{c}$ of side-length $a$ is drawn with probability $1/\Phi$. If $\mathfrak{c}$ is non-empty, $\op{ComponentSearch}(r_j,\mathfrak{c})$ reports the cells of $C(\mathfrak{c})$ one at a time, so by \cref{lem:stopping} the output is $\Phi$ with probability $1/|C(\mathfrak{c})|$ and $0$ otherwise; if $\mathfrak{c}$ is empty, the output is $0$. Hence,
\[
  \mathbb E[X]=\sum_C\ \sum_{\mathfrak{c}\in C}\frac1\Phi\cdot\frac{\Phi}{|C|}=\sum_C1=\kappa_H(r_j),
\]
where $C$ ranges over the components of $H(r_j)$. Since $X\in\{0,\Phi\}$, $\mathbb E[X^2]=\Phi\,\mathbb E[X]$. 

By \cref{lem:stopping} the search will encounter 
at most $2+\ln|C(\mathfrak{c})|\le2+d \log\Delta$ cells in expectation since $|C(\mathfrak{c})|\le(\Delta/a)^d\le\Delta^{d}$. For each of those cells, it may have to query at most $O(\sqrt{d}/\eps)^d$ neighboring cells for \op{RangeEmptiness}. 
\end{proof}

Sampling points gives the analogous guarantees, with $n$ in place of $\Phi$ and the proxy components chosen by the implementation in place of the components of $H(r_j)$. 
\begin{restatable}[Point sampling]{lemma}{rsPoint}
\label{lem:point}
Let $j$ be an estimated scale, $X$ the output of \op{PointEstimate}$(r_j)$, and $S(p)=S_{r_j}(p)$ the proxy component of $p$ used by \op{InverseProxySize}, for every point $p$ of $P$. Then $0\le X\le n$, $\mathbb E[X]=\sum_{p\in P}1/|S(p)|$ and $\mathbb E[X^2]\le n\,\kappa(r_j)$.
\end{restatable}

\begin{proof}
\op{SamplePoint} returns each point $p$ of $P$ with probability $1/n$. Given $p$, the output is $n\cdot\op{InverseProxySize}(r_j,p)$, whose conditional expectation is $n/|S(p)|$. Hence
\[
  \mathbb E[X]=\sum_{p\in P}\frac1n\cdot\frac n{|S(p)|}=\sum_{p\in P}\frac1{|S(p)|}.
\]
Since \op{InverseProxySize} returns a number in $[0,1]$, $0\le X\le n$, so $\mathbb E[X^2]\le n\,\mathbb E[X]\le n\,\kappa(r_j)$ by \cref{lem:proxy}.
\end{proof}

\subsection{Accuracy}
Together with \cref{lem:discrete}, these expectations bound the bias of $\hat U$, and the second moments, with the sample sizes $s_j$ and the lower bound on $\MST(P)$ from \cref{lem:sampled}, bound its variance, which implies the following accuracy guarantee.
\begin{restatable}[Accuracy]{theorem}{rsAccuracy}
\label{thm:accuracy}
With probability at least $7/8$ the output of \cref{alg:main} satisfies $(1-2\eps)\MST(P)\le\hat U\le(1+2\eps)\MST(P)$.
\end{restatable}

\begin{proof}
 By linearity of expectation, $\mathbb E[\hat U]=\sum_{j=0}^{J-1}\eps r_j(\mathbb E[\hat\kappa_j]-1)$. First, we show that $\mathbb E[\hat U]$ is close to $\MST$, and then that $\hat U$ is close to $\mathbb E[\hat U]$ with probability at least $7/8$. At an exact scale, $\hat\kappa_j=\kappa_H(r_j)$ by \cref{lem:sampled}. At an estimated scale, $X_1,\dots,X_{s_j}$ are independent copies of the output of \op{PositionEstimate}$(r_j)$ if $\Phi_j<n$, and of \op{PointEstimate}$(r_j)$ otherwise. So by \cref{lem:position,lem:point}, $\mathbb E[\hat\kappa_j]=\kappa_H(r_j)$ if $\Phi_j<n$, and $\mathbb E[\hat\kappa_j]=\sum_{p\in P}1/|S_{r_j}(p)|$ if $\Phi_j=n$, where $S_{r_j}(p)$ are the proxy components used by \op{InverseProxySize}. By \cref{lem:sandwich,lem:proxy}, $\kappa(r_{j+1})\le\mathbb E[\hat\kappa_j]\le\kappa(r_j)$ for every $j$, so \cref{lem:discrete}, applied with $k(r_j)=\mathbb E[\hat\kappa_j]$, gives
\[(1-3\eps/2)\MST\le\mathbb E[\hat U]\le(1+\eps)\MST.\]

For the variance, by \cref{lem:position,lem:point,lem:sandwich}, $\mathrm{Var}(\hat\kappa_j)=\mathrm{Var}(X_1)/s_j\le\mathbb E[X_1^2]/s_j\le\Phi_j\kappa(r_j)/s_j$. The estimated scales use independent samples, so their variances add. By \cref{lem:sampled} every estimated scale has $r_j<\MST$, and consecutive scales differ by the factor $1+\eps$, so $\sum_j\eps r_j<(1+\eps)\MST$; moreover $\sum_j\eps r_j(\kappa(r_j)-1)\le U[\kappa]\le(1+\eps)\MST$ by \cref{lem:discrete}. 
 Since $\kappa(r_j)=(\kappa(r_j)-1)+1$, adding the two bounds gives $\sum_j\eps r_j\kappa(r_j)<2(1+\eps)\MST\le5\MST/2$.

Since 
$s_j\ge320\cdot3^d\Phi_jr_j/(\eps BA^*)$ and $BA^*<4\cdot3^d\MST$ (\cref{lem:sampled}), we have:
\[
  \mathrm{Var}(\hat U)=\sum_j\eps^2r_j^2\,\mathrm{Var}(\hat\kappa_j)
  \le\sum_j\eps^2r_j^2\cdot\frac{\Phi_j\kappa(r_j)}{s_j}
  \le\frac{\eps^2BA^*}{320\cdot3^d}\sum_j\eps r_j\kappa(r_j)
  \le\frac{\eps^2\MST^2}{32},
\]
where the sums are over the estimated scales. By Chebyshev's inequality, $|\hat U-\mathbb{E}[\hat{U}]|\le\eps\MST/2$ with probability at least $7/8$, and then $\hat U\ge(1-3\eps/2)\MST-\eps\MST/2=(1-2\eps)\MST$ and $\hat U\le(1+\eps)\MST+\eps\MST/2\le(1+2\eps)\MST$.
\end{proof}

\subsection{Bounding the primitive calls}
It remains to bound the number of queries; we first bound the total number of samples, which decrease geometrically on both sides of the scale where the two sample sizes $s_{\mathrm{pos}}$ and $s_{\mathrm{pt}}$ meet (cf.~Eq.~(\ref{eqn:def:pos:pt})). 
\begin{restatable}[Sample sizes]{lemma}{rsSampleSizes}
\label{lem:sample-sizes}
Let  $I_{E}\subseteq [J]$ be the set of indices corresponding to estimated scales. Then, 
\[
   \sum_{j\in I_{E}} s_j\le\begin{cases}
    J+6400\cdot3^d\sqrt d\,n^{\frac{d-1}{2d-1}}\cdot \eps^{-3}&\text{if }d\ge2,\\
    J\,(1+7680\cdot\eps^{-2})&\text{if }d=1.
  \end{cases}
\]
\end{restatable}

\begin{proof}
By the choice of $s_j$ in \cref{alg:main}, we have \[s_j\le1+ \frac{320\cdot3^d\,\Phi_jr_j}{\eps BA^*},\] and there are at most $J$ estimated scales. For $d\ge2$,
\[
B\ge n^{\frac{d-1}{2d-1}} \implies \left(\frac{n}{B}\right)^{\frac{d-1}{d}}\le n^{\frac d{2d-1}\cdot\frac{d-1}d}=n^{\frac{d-1}{2d-1}}
\]
Hence, for the case $d\geq 2$, it suffices to show
\[
  \sum_j\frac{\Phi_j\,r_j}{BA^*}\le\frac5{2\eps}\cdot\frac{8\sqrt d}{\eps}\Big(\frac nB\Big)^{(d-1)/d},
\]
since $320\cdot\frac52\cdot8=6400$. For $d=1$ it suffices to show $\Phi_jr_j/(BA^*)\le8/\eps$ at every estimated scale, since $320\cdot3\cdot8=7680$. Recall that $\Phi_j=\min\{|\calC|(2A^*/a(r_j))^d,\,n\}$. We bound $\Phi_jr_j/(BA^*)$ in two ways, once with each term of the minimum.

First, $|\calC|\le B$ by \cref{lem:sampled}, and $a(r_j)\ge\eps r_j/(4\sqrt d)$ by \eqref{eq:a-lower}, so $2A^*/a(r_j)\le8\sqrt d\,A^*/(\eps r_j)$. Hence,
\begin{equation}
\label{ineq:positions}
 \frac{\Phi_j\,r_j}{BA^*}\le\frac{|\calC|}B\Big(\frac{2A^*}{a(r_j)}\Big)^d\frac{r_j}{A^*}\le\Big(\frac{8\sqrt d}{\eps}\Big)^d\Big(\frac{A^*}{r_j}\Big)^{d-1}.    
\end{equation}
Moreover, $\Phi_j\le n$, so
\begin{equation}
\label{ineq:points}
  \frac{\Phi_j\,r_j}{BA^*}\le\frac nB\cdot\frac{r_j}{A^*}.  
\end{equation}
  
The upper bound from Inequality~\ref{ineq:positions} comes from the positions and is small at coarse scales, while the upper bound of Inequality~\ref{ineq:points} comes from the points and is small at fine scales. For $d=1$ the first bound (Ineq.~\ref{ineq:positions}) is $8/\eps$, which proves the lemma in this case.

Now let $d\ge2$, and let
\[
  r^*=\frac{8\sqrt d}{\eps}\Big(\frac Bn\Big)^{1/d}A^*\qquad\text{and}\qquad M=\frac{8\sqrt d}{\eps}\Big(\frac nB\Big)^{(d-1)/d}.
\]
At $r_j=r^*$, Inequalities~\ref{ineq:positions} and~\ref{ineq:points} both give the bound $M$. At a scale with $r_j\le r^*$, Inequality~\ref{ineq:points} yields
\[
  \frac{\Phi_j\,r_j}{BA^*}\le\frac nB\cdot\frac{r_j}{A^*}=M\,\frac{r_j}{r^*}.
\]
At a scale with $r_j>r^*$, Inequality~\ref{ineq:positions} yields
\[
  \frac{\Phi_j\,r_j}{BA^*}\le\Big(\frac{8\sqrt d}{\eps}\Big)^d\Big(\frac{A^*}{r_j}\Big)^{d-1}=M\Big(\frac{r^*}{r_j}\Big)^{d-1}\le M\,\frac{r^*}{r_j}.
\]

Consecutive scales differ by the factor $1+\eps$. So if $r_{j_1}$ is the largest scale with $r_{j_1}\le r^*$, then $r_{j_1-i}/r^*\le(1+\eps)^{-i}$, and if $r_{j_0}$ is the smallest scale with $r_{j_0}>r^*$, then $r^*/r_{j_0+i}<(1+\eps)^{-i}$. Hence
\[
  \sum_j\frac{\Phi_j\,r_j}{BA^*}\le M\sum_{r_j\le r^*}\frac{r_j}{r^*}+M\sum_{r_j>r^*}\frac{r^*}{r_j}\le2M\sum_{i\ge0}(1+\eps)^{-i}=\frac{2(1+\eps)M}\eps\le\frac{5M}{2\eps},
\]
using $\eps\le1/4$ in the last step.
\end{proof}

Adding the cost of the enumeration bounds the number of primitive calls of \cref{alg:main}; the cost of each sample depends on the model and is bounded in \cref{sec:primitives}.
\begin{restatable}[Calls]{theorem}{rsCalls}
\label{thm:calls}
\cref{alg:main} makes $n^{(d-1)/(2d-1)}\cdot(d/\eps)^{O(d)}\cdot\polylog\Delta$ calls to \op{RangeEmptiness} in the enumeration, and it takes $n^{(d-1)/(2d-1)}\cdot(d/\eps)^{O(d)}\cdot\polylog\Delta$ samples, each a run of \op{PositionEstimate} or \op{PointEstimate}.
\end{restatable}

\begin{proof}
The enumeration tests the children of at most $B$ cells at each of at most $L+1$ levels, so it makes at most $2^dB(L+1)$ calls. Since $B\le n^{(d-1)/(2d-1)}+16\cdot3^d\sqrt d/\eps+1$ by its definition in \cref{sec:alg} and $L=\log\Delta$, this is $n^{(d-1)/(2d-1)}\cdot(d/\eps)^{O(d)}\cdot\polylog\Delta$. The exact scales need no calls to the primitives. At an estimated scale $j$ the algorithm takes $s_j$ samples, so it takes $\sum_{j\in I_E}s_j$ samples in total. Since $J=O(\eps^{-1}\log(d\Delta/\eps))$, the bound of \cref{lem:sample-sizes} on this sum is also $n^{(d-1)/(2d-1)}\cdot(d/\eps)^{O(d)}\cdot\polylog\Delta$.
\end{proof}

\section{Implementing the primitives}
\label{sec:primitives}

\begin{figure}[ht]
\centering
\resizebox{\textwidth}{!}{%
\begin{tikzpicture}[>=Latex, font=\scriptsize]

  \begin{scope}[xshift=0cm]
    \draw[rounded corners=3pt, draw=gray!55, fill=gray!2] (-4.40,-2.45) rectangle (4.40,2.88);
    \node[font=\scriptsize\bfseries, text width=8.4cm, align=center, anchor=north] at (0,2.76)
      {(a) Counting model ($\Count$): $O(\sqrt{d}/\eps)^d \log\Delta$ queries/sample};

    \node[font=\scriptsize\bfseries, text=blue!80!black] at (-2.35,1.72) {$\op{SamplePoint}()$: tree descent};
    \node[draw=blue!75!black, fill=blue!10, rounded corners=2pt, inner sep=2.2pt, font=\scriptsize] (rootC) at (-2.35,1.22) {$n = 12$};
    \node[draw=gray!60, fill=white, rounded corners=2pt, inner sep=2pt, font=\scriptsize] (c1) at (-3.55,0.28) {$3$};
    \node[draw=blue!80!black, fill=blue!18, thick, rounded corners=2pt, inner sep=2pt, font=\scriptsize] (c2) at (-2.35,0.28) {$7$};
    \node[draw=gray!60, fill=white, rounded corners=2pt, inner sep=2pt, font=\scriptsize] (c3) at (-1.15,0.28) {$2$};
    \node[draw=red!80!black, fill=orange!35, thick, rounded corners=2pt, inner sep=2.2pt, font=\scriptsize] (leafC) at (-2.35,-0.72) {leaf $\{p\}$ ($1$)};

    \draw[->, gray!60, thin] (rootC) -- (c1);
    \draw[->, blue!80!black, thick] (rootC) -- node[right=2pt, font=\tiny\bfseries] {$7/12$} (c2);
    \draw[->, gray!60, thin] (rootC) -- (c3);
    \draw[->, blue!80!black, thick, densely dashed] (c2) -- node[right=2pt, font=\tiny] {$L$ steps} (leafC);
    \node[font=\tiny, text=gray!80!black] at (-2.35,-1.32) {$\le 2^d L$ queries};

    \draw[gray!35, thin] (-0.42,-1.45) -- (-0.42,1.82);

    \node[font=\scriptsize\bfseries, text=teal!80!black] at (1.98,1.72) {$\op{InverseProxySize}$: cell batches};
    \foreach \x/\y/\cnt in {0.15/0.62/4, 1.55/0.62/5, 2.95/0.62/3} {
      \filldraw[fill=teal!16, draw=teal!80!black, semithick, rounded corners=2pt] (\x,\y) rectangle (\x+0.88,\y+0.68);
      \node[font=\scriptsize\bfseries] at (\x+0.44,\y+0.34) {$+\cnt$};
    }
    \draw[->, teal!80!black, semithick] (1.03,0.96) -- (1.55,0.96);
    \draw[->, teal!80!black, semithick] (2.43,0.96) -- (2.95,0.96);
    \node[text width=4.2cm, align=center, font=\scriptsize, text=black!85] at (1.98,-0.25)
      {Each visited cell $\mathfrak{c}' \in C(\mathfrak{c})$ reveals all $n(\mathfrak{c}') = \Count(\mathfrak{c}')$ points as \textbf{1 batch} in \textbf{1 query}};

    \node[fill=blue!6, draw=blue!60!black, rounded corners=2pt, inner sep=2.5pt,
          text width=8.2cm, align=center, font=\scriptsize]
      at (0,-2.02) {Telescoping ratios $n(\mathfrak{c}'')/n(\mathfrak{c}')$ give exact $1/n$; zero sub-cell descent in BFS};
  \end{scope}

  \begin{scope}[xshift=9.40cm]
    \draw[rounded corners=3pt, draw=gray!55, fill=gray!2] (-4.40,-2.45) rectangle (4.40,2.88);
    \node[font=\scriptsize\bfseries, text width=8.4cm, align=center, anchor=north] at (0,2.76)
      {(b) Sampling model ($\Empty, \Samp$): $O(\sqrt{d}/\eps)^d \log^2\Delta$ queries/sample};

    \node[font=\scriptsize\bfseries, text=blue!80!black] at (-2.75,1.72) {$\op{SamplePoint}()$};
    \node[draw=blue!80!black, fill=blue!12, thick, rounded corners=2pt, inner sep=3.5pt, font=\scriptsize\bfseries] (sampBox) at (-2.75,0.58) {$\Samp() \to p$};
    \node[font=\scriptsize, text=teal!80!black] at (-2.75,-0.18) {\textbf{$1$ query}};

    \draw[gray!35, thin] (-1.35,-1.45) -- (-1.35,1.82);

    \node[font=\scriptsize\bfseries, text=red!80!black] at (1.50,1.72) {$\op{InverseProxySize}$: lazy DFS in $\mathfrak{c}'$};
    \node[draw=teal!80!black, fill=teal!12, rounded corners=2pt, inner sep=2.2pt, font=\scriptsize] (cellRoot) at (1.50,1.18) {cell $\mathfrak{c}'$};
    \node[draw=gray!55, fill=gray!15, rounded corners=2pt, inner sep=2pt, font=\scriptsize, text=gray!70!black] (e1) at (-0.25,0.32) {$\emptyset$};
    \node[draw=teal!80!black, fill=teal!16, semithick, rounded corners=2pt, inner sep=2pt, font=\scriptsize] (ne1) at (1.35,0.32) {$\ne\emptyset$};
    \node[draw=teal!80!black, fill=gray!8, densely dashed, rounded corners=2pt, inner sep=2.2pt, font=\scriptsize] (ne2) at (3.10,0.32) {unvisited};

    \node[draw=teal!80!black, fill=teal!22, rounded corners=2pt, inner sep=2pt, font=\scriptsize] (p1) at (0.55,-0.62) {$p_1$};
    \node[draw=red!85!black, fill=red!20, thick, rounded corners=2pt, inner sep=2pt, font=\scriptsize, text=red!85!black] (p2) at (2.15,-0.62) {$p_{W+1}$!};

    \draw[->, gray!55, thin] (cellRoot) -- (e1);
    \draw[->, teal!80!black, semithick] (cellRoot) -- (ne1);
    \draw[->, gray!55, densely dotted] (cellRoot) -- (ne2);
    \draw[->, teal!80!black, semithick] (ne1) -- (p1);
    \draw[->, red!80!black, thick] (ne1) -- node[right=2pt, font=\tiny\bfseries, text=red!80!black] {halt!} (p2);

    \node[font=\tiny, text=gray!80!black] at (1.50,-1.32) {$\le 2^d L$ emptiness queries per revealed point};

    \node[fill=teal!7, draw=teal!65!black, rounded corners=2pt, inner sep=2.5pt,
          text width=8.2cm, align=center, font=\scriptsize]
      at (0,-2.02) {DFS enters only non-empty subcells and aborts immediately when $N = W + 1$};
  \end{scope}

\end{tikzpicture}%
}
\caption{Model-specific implementations of $\op{SamplePoint}$ and $\op{InverseProxySize}(r,p)$. \textbf{(a)}~In the counting model, proportional quadtree descent samples a uniform point in $\le 2^d L$ queries, while $\Count(\mathfrak{c}')$ reveals all points of each BFS cell in a single batch. \textbf{(b)}~In the sampling model, $\Samp()$ takes $1$ query, while lazy depth-first $\Empty$ descent inside each BFS cell uncovers points one at a time and halts mid-cell once $W + 1$ points are reached.}
\label{fig:models-impl}
\end{figure}
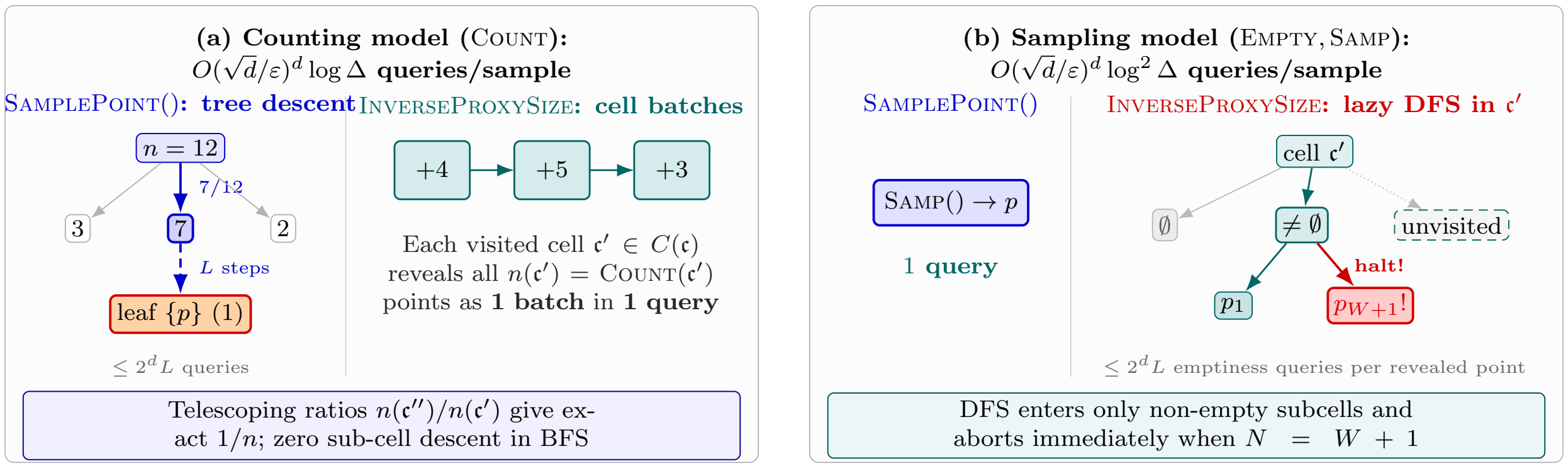

To complete the proof of \cref{thm:main-intro}, we provide concrete implementations of the three primitives ($\op{RangeEmptiness}$, $\op{SamplePoint}$, and $\op{InverseProxySize}$) in both the counting and sampling models 
(cf.~\cref{alg:primitives}, illustrated in \cref{fig:models-impl}). 
In both models, given $p \in P$, the procedure $\op{InverseProxySize}(r, p)$ chooses the proxy component $S_r(p)$ to be the cell component $S^H_r(p)$ (\cref{lem:cell-proxy}): it computes the index of the canonical cell $\mathfrak{c} \in G_{\lambda(r)}$ containing $p$ without queries, draws $W = \lfloor 1/U \rfloor$ for $U \sim \mathrm{Uniform}(0,1]$, and runs $\op{ComponentSearch}(r, \mathfrak{c})$, applying the random stopping rule of \cref{lem:stopping} to the points of $S^H_r(p)$ as cells are yielded. The two models differ only in how $\op{SamplePoint}$ draws $p$ and how the points inside each yielded cell $\mathfrak{c}'$ are uncovered.

\begin{algorithm}[!ht]
\caption{Model implementations of $\op{SamplePoint}()$ and $\op{InverseProxySize}(r, p)$}
\label{alg:primitives}
\begin{algorithmic}[1]
\Statex \textbf{Counting model} (initially query $n \gets \Count([\Delta]^d)$; $\op{RangeEmptiness}(\mathfrak{c})$ returns $[\Count(\mathfrak{c}) = 0]$):
\Procedure{SamplePoint}{}
  \State $\mathfrak{c}' \gets [\Delta]^d$
  \While{side-length of $\mathfrak{c}'$ is $> 1$}
    \State query $\Count(\mathfrak{c}'')$ for all $\mathfrak{c}'' \in \child(\mathfrak{c}')$
    \State move $\mathfrak{c}' \gets \mathfrak{c}''$ with probability $\Count(\mathfrak{c}'')/\Count(\mathfrak{c}')$
  \EndWhile
  \State \Return the unique grid point in $\mathfrak{c}'$
\EndProcedure
\Procedure{InverseProxySize}{$r, p$}
  \State let $\mathfrak{c} \in G_{\lambda(r)}$ be the cell containing $p$;\quad draw $U \sim \mathrm{Uniform}(0,1]$;\quad $W \gets \lfloor 1/U \rfloor$;\quad $N \gets 0$
  \For{each cell $\mathfrak{c}'$ yielded by $\op{ComponentSearch}(r, \mathfrak{c})$ \textnormal{(reusing cached $\Count$ values)}}
    \State $N \gets N + \Count(\mathfrak{c}')$
    \If{$N > W$}
      \State \Return $0$
    \EndIf
  \EndFor
  \State \Return $1$
\EndProcedure

\vspace{4pt}
\Statex \textbf{Sampling model} ($n$ is given; $\op{RangeEmptiness}(\mathfrak{c})$ calls $\Empty(\mathfrak{c})$; $\op{SamplePoint}()$ calls $\Samp()$):
\Procedure{InverseProxySize}{$r, p$}
  \State let $\mathfrak{c} \in G_{\lambda(r)}$ be the cell containing $p$;\quad draw $U \sim \mathrm{Uniform}(0,1]$;\quad $W \gets \lfloor 1/U \rfloor$;\quad $N \gets 0$
  \For{each cell $\mathfrak{c}'$ yielded by $\op{ComponentSearch}(r, \mathfrak{c})$}
    \State invoke $\op{ListPoints}(\mathfrak{c}')$
  \EndFor
  \State \Return $1$
\EndProcedure
\Procedure{ListPoints}{$\mathfrak{c}'$}
  \If{side-length of $\mathfrak{c}'$ is $1$}
    \State $N \gets N + 1$;\quad \textbf{if} $N > W$ \textbf{then halt} $\op{InverseProxySize}$ and \textbf{return} $0$
  \Else
    \For{each $\mathfrak{c}'' \in \child(\mathfrak{c}')$}
      \If{\textbf{not} $\Empty(\mathfrak{c}'')$}
        \State $\op{ListPoints}(\mathfrak{c}'')$
      \EndIf
    \EndFor
  \EndIf
\EndProcedure
\end{algorithmic}
\end{algorithm}

\subsection{Counting model}

In the counting model, $\Count([\Delta]^d)$ supplies $n$ in one initial query. During $\op{SamplePoint}()$, transitioning from $\mathfrak{c}'$ to each child $\mathfrak{c}''$ with probability $n(\mathfrak{c}'')/n(\mathfrak{c}')$ telescopes across the $L$ quadtree levels to $1/n$ per point of $P$. Meanwhile, in $\op{InverseProxySize}(r, p)$, every non-empty neighbor cell $\mathfrak{c}''$ discovered during $\op{ComponentSearch}(r, \mathfrak{c})$ already has its exact count $\Count(\mathfrak{c}'')$ known from its emptiness test (plus one query $\Count(\mathfrak{c})$ for the starting cell), revealing $S^H_r(p)$ in one batch per cell of $C(\mathfrak{c})$ and requiring only $O(\sqrt{d}/\eps)^d \log\Delta$ queries in expectation.

\begin{restatable}[Counting model]{lemma}{rsCounting}
\label{lem:counting}
In the counting model, the three primitives can be implemented so that they meet their specifications, $\op{RangeEmptiness}$ makes $1$ query, $\op{SamplePoint}$ makes at most $2^d L$ queries, and $\op{InverseProxySize}$ (and hence every run of $\op{PointEstimate}$ or $\op{PositionEstimate}$) makes $O(\sqrt{d}/\eps)^d \cdot \log\Delta$ queries in expectation, conditioned on all prior queries. Consequently, with probability at least $7/8$, \cref{alg:main} outputs $\hat U$ satisfying $(1-2\eps)\MST(P) \le \hat U \le (1+2\eps)\MST(P)$ using $n^{(d-1)/(2d-1)} \cdot (d/\eps)^{O(d)} \cdot \polylog\Delta$ queries in expectation.
\end{restatable}

\begin{proof}
For any point $q \in P$, let $[\Delta]^d = \mathfrak{c}_L \supset \mathfrak{c}_{L-1} \supset \dots \supset \mathfrak{c}_0 = \{q\}$ be its ancestor chain of canonical cells. $\op{SamplePoint}()$ reaches $\mathfrak{c}_0$ with probability $\prod_{\ell=0}^{L-1} \big(n(\mathfrak{c}_\ell)/n(\mathfrak{c}_{\ell+1})\big) = n(\mathfrak{c}_0)/n(\mathfrak{c}_L) = 1/n$, making $2^d$ queries at each of the $L$ levels.

In $\op{InverseProxySize}(r, p)$, $\op{ComponentSearch}(r, \mathfrak{c})$ yields the cells of $C(\mathfrak{c})$ in a fixed deterministic order, and each yielded cell $\mathfrak{c}'$ reveals its $n(\mathfrak{c}') \ge 1$ points as a single batch. Since these batches partition the proxy component $S^H_r(p)$ (\cref{lem:cell-proxy}), \cref{lem:stopping} implies $\mathbb{E}[Z] = 1/|S^H_r(p)|$, and at most $\min\{|C(\mathfrak{c})|, W + 1\}$ cells are yielded. Their expectation is at most $2 + \ln|C(\mathfrak{c})| \le 2 + d\ln\Delta$ as $|C(\mathfrak{c})| \le \Delta^d$. Each expanded cell makes at most $\nu = (8\sqrt{d}/\eps + 5)^d$ 
queries to $\Count$ (whose values are reused when those cells are yielded), plus $1$ query for $\Count(\mathfrak{c})$ if $a(r) > 1$. Hence $\op{InverseProxySize}$ makes $O(\sqrt{d}/\eps)^d \log\Delta$ queries in expectation. Adding the $2^d L$ queries of $\op{SamplePoint}$ keeps $\op{PointEstimate}$ at $O(\sqrt{d}/\eps)^d \log\Delta$ expected queries, matching $\op{PositionEstimate}$ (\cref{lem:position}). Including the initial root query for $n$, the result follows from \cref{thm:accuracy,thm:calls} and linearity of expectation.
\end{proof}

\subsection{Sampling model}

In the sampling model, $\Samp()$ implements $\op{SamplePoint}()$ in a single query, while \\ $\op{InverseProxySize}(r, p)$ uncovers the points inside each yielded cell $\mathfrak{c}'$ one by one via the depth-first emptiness traversal $\op{ListPoints}(\mathfrak{c}')$ (\cref{fig:models-impl}(b)). Because $\op{ListPoints}$ only recurses into \emph{non-empty} children and traverses depth-first, every entered subcell of side-length $> 1$ is guaranteed to yield at least one leaf point of $P$ before any sibling branch is visited, and thus before the stopping threshold $W + 1$ can abort the search. Charging the $2^d$ child emptiness checks of each entered internal subcell to that revealed point bounds the listing overhead by $2^d L$ queries per revealed point, yielding $O(\sqrt{d}/\eps)^d \log^2\Delta$ expected queries per sample.

\begin{restatable}[Sampling model]{lemma}{rsSampling}
\label{lem:sampling}
In the sampling model, the three primitives can be implemented so that they meet their specifications, $\op{RangeEmptiness}$ and $\op{SamplePoint}$ make $1$ query each, and $\op{InverseProxySize}$ makes $O(\sqrt{d}/\eps)^d \cdot \log^2\Delta$ queries in expectation, conditioned on all prior queries (so every run of $\op{PointEstimate}$ or $\op{PositionEstimate}$ makes $O(\sqrt{d}/\eps)^d \cdot \log^2\Delta$ queries in expectation). Consequently, with probability at least $7/8$, \cref{alg:main} outputs $\hat U$ satisfying $(1-2\eps)\MST(P) \le \hat U \le (1+2\eps)\MST(P)$ using $n^{(d-1)/(2d-1)} \cdot (d/\eps)^{O(d)} \cdot \polylog\Delta$ queries in expectation.
\end{restatable}

\begin{proof}
Calling $\Samp()$ draws each point of $P$ with probability $1/n$ using $1$ query. Inside the procedure \op{InverseProxySize}$(r, p)$, $\op{ListPoints}(\mathfrak{c}')$ uncovers the points of $S^H_r(p)$ (\cref{lem:cell-proxy}) one point per batch in deterministic order, halting as soon as $N = W + 1$. By \cref{lem:stopping}, the output $Z \in \{0,1\}$ satisfies $\mathbb{E}[Z] = 1/|S^H_r(p)|$, and the number of revealed points is at most $\min\{m, W + 1\}$, where $m = |S^H_r(p)| \le n \le \Delta^d$, so at most $2 + \ln n \le 2 + d\ln\Delta$ points in expectation.

Inside $\op{ComponentSearch}(r, \mathfrak{c})$, a cell $\mathfrak{c}'$ has its candidate neighbors queried only \emph{after} \\ $\op{ListPoints}(\mathfrak{c}')$ completes with $N \le W$; since $n(\mathfrak{c}') \ge 1$, the number of expanded cells cannot exceed the number of revealed points, costing at most $\nu = (8\sqrt{d}/\eps + 5)^d$ 
emptiness queries per revealed point. Meanwhile, inside $\op{ListPoints}$, every entered subcell $\mathfrak{c}''$ of side-length $> 1$ is non-empty, and depth-first recursion reaches at least one point in $P \cap \mathfrak{c}''$ before halting. Each revealed point has at most $\lambda(r) \le L$ such strict ancestor subcells within its cell $\mathfrak{c}' \in G_{\lambda(r)}$, and each entered subcell queries $\Empty$ on its $2^d$ children, costing at most $2^d L$ queries per revealed point. Thus $\op{InverseProxySize}$ makes at most $(2 + d\ln\Delta)(\nu + 2^d L) = O(\sqrt{d}/\eps)^d \log^2\Delta$ queries in expectation, and therefore so does $\op{PointEstimate}$ (which adds $1$ query for $\Samp()$) as well as $\op{PositionEstimate}$ (\cref{lem:position}). Combining \cref{thm:accuracy,thm:calls} with linearity of expectation completes the proof.
\end{proof}

\subsection{Proof of \texorpdfstring{\cref{thm:main-intro}}{Theorem 1}}

The proof of \cref{thm:main-intro} combines query bounds of our implementations in both models (\cref{lem:counting,lem:sampling}) with the accuracy and sample size bounds (\cref{thm:accuracy,thm:calls}).

\rsMain*

\begin{proof}
Run \cref{alg:main} with the primitive implementations of \cref{alg:primitives}. By \cref{lem:counting,lem:sampling}, in both the counting and sampling models a single run outputs $\hat U \in [(1-2\eps)\MST(P), (1+2\eps)\MST(P)]$ with probability at least $7/8$ using at most $Q_{\mathrm{exp}} = n^{(d-1)/(2d-1)} \cdot (d/\eps)^{O(d)} \cdot \polylog\Delta$ queries in expectation (where $Q_{\mathrm{exp}}$ is the explicit query bound from \cref{lem:counting,lem:sampling}).

For any $\delta \in (0,1/2]$, modify each trial so that it aborts and outputs $0$ if it reaches $16\,Q_{\mathrm{exp}}$ queries. By Markov's inequality, a trial exceeds $16\,Q_{\mathrm{exp}}$ queries with probability at most $1/16$; by a union bound, each truncated trial outputs a value outside $[(1-2\eps)\MST(P), (1+2\eps)\MST(P)]$ with probability at most $\frac{1}{8} + \frac{1}{16} = \frac{3}{16}$.

Run $g = \lceil 8\ln(1/\delta) \rceil$ independent truncated trials yielding $\hat U^{(1)}, \dots, \hat U^{(g)}$, and output their median $\hat U_{\mathrm{med}}$ (say the $\lceil g/2 \rceil$-th smallest value). Let $Y_i = \mathbf{1}\big[\hat U^{(i)} \notin [(1-2\eps)\MST(P), (1+2\eps)\MST(P)]\big]$, so $Y_1,\dots,Y_g \in \{0,1\}$ are independent with $\mathbb{E}[Y_i] \le 3/16$. If $\hat U_{\mathrm{med}} < (1-2\eps)\MST(P)$, at least $\lceil g/2 \rceil \ge g/2$ runs returned values below $(1-2\eps)\MST(P)$; symmetrically, if $\hat U_{\mathrm{med}} > (1+2\eps)\MST(P)$, at least $g - \lceil g/2 \rceil + 1 \ge g/2$ runs returned values above $(1+2\eps)\MST(P)$. In either case $\frac{1}{g}\sum_{i=1}^g Y_i \ge \frac{1}{2}$, which by Hoeffding's inequality occurs with probability at most
\[
  \Pr\!\left[\frac{1}{g}\sum_{i=1}^g Y_i - \frac{3}{16} \;\ge\; \frac{5}{16}\right]
  \;\le\; \exp\!\left(-2g\Big(\frac{5}{16}\Big)^2\right)
  \;=\; \exp\!\left(-\frac{25}{128}g\right)
  \;\le\; e^{-g/8}
  \;\le\; \delta.
\]
Deterministically, the $g$ truncated trials use at most $16g\,Q_{\mathrm{exp}} = n^{(d-1)/(2d-1)} \cdot (d/\eps)^{O(d)} \cdot \polylog\Delta \cdot O(\log(1/\delta))$ queries in the worst case.
\end{proof}

\section{Lower bound}
\label{sec:lowerbound}

\subsection{Main result for the range queries model}
We will show a lower bound of $\Omega(n^{(d-1)/(2d-1)})$ range-counting queries for every constant $d\geq 2$, and constant approximation factor $c\geq 1$, which matches the main dependence on $n$ in our upper bound of \Cref{thm:main-intro} up to polylogarithmic terms for any constant $d\geq 2,\eps>0$.

In the following, we use the notation $[k]=\{0,\dots,k-1\}$.

\begin{theorem}[Formal version of \cref{thm:lb:main-intro} for the range-counting model]
\label{thm:lb}
Fix any $d\geq 2$ and $c\geq 1$, and let $n_0 = 8d^2(128c\,d^{5/2})^{d/(d-1)}$. For every integer $n \ge n_0$, there exist an integer $R \ge 4d^2$, a set $P_0$ of $n$ points in $[n+1]^d$, and $R$ further instances $P_j$, $j \in \{1,\ldots,R\}$, such that every randomized algorithm that, on each $P \in \{P_0,P_1,\ldots,P_R\}$, outputs with probability at least $2/3$ a value $v$ satisfying $\MST(P) \le v \le c\,\MST(P)$ using orthogonal range-counting queries makes, in expectation on input $P_0$ and thus also in the worst case, at least
\begin{equation}
  \frac{16}{25}\cdot \frac{(n/2)^{(d-1)/(2d-1)}}{6d(d-1)\,(32c\sqrt d)^{d/(2d-1)}} = \Omega(n^{(d-1)/(2d-1)})
\label{eqn:lb:bounded}
\end{equation}
queries.
\end{theorem}

\begin{figure}[!ht]
    \centering
    \includegraphics[width=0.4\linewidth, page=1]{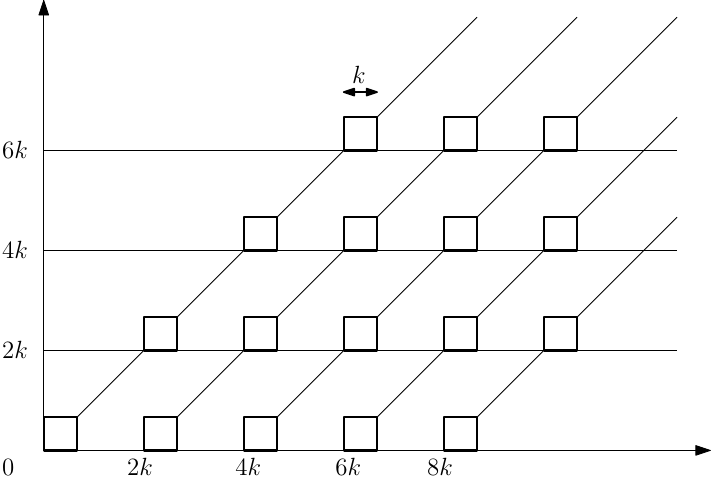} \quad \includegraphics[width=0.25\linewidth, page=2]{./Figs/LB_Grids.pdf} \quad \includegraphics[width=0.25\linewidth, page=3]{./Figs/LB_Grids.pdf}
    \caption{Left: The $h^2$ gadgets placed in a sheared $d$-dimensional grid. Each gadget has a side length $k$. Middle: a ``cheap'' gadget $C$. Right: an ``expensive'' gadget $E$ (its existence is guaranteed by \cref{lem:lb:witness}). In both $C$ and $E$, each row/column takes each value in $[k]$ exactly once.}
    \label{fig:lb:basicstructure}
\end{figure}

We prove this theorem in two steps: first, we deal with a fixed value of $n$, and later we generalize to arbitrary values $n\geq n_0$ by padding the input with points that are common to all instances and do not modify the main proof arguments beyond a few changed constants. The $n$-point input is always contained in a grid $[n+1]^d \subset [0,n]^d$. Subsequently, we discuss changes needed for emptiness and sampling queries, which do not affect the lower bound and finally complete the proof of \cref{thm:lb:main-intro}.

\subsection{Proof of \texorpdfstring{\cref{thm:lb}}{Theorem 21} for a fixed value of \texorpdfstring{$n$}{n}}
First let $K=(32c\sqrt d\,R)^{d/(d-1)}$. Bertrand-Chebyshev's theorem ensures that for each $K>3$, there exists at least one prime $k$ with $K<k<2K-2$. We let $k$ be any such prime with $K<k\leq 2K$, and $n=Rk$. We will show that the expected number of queries is at least $\frac R{6d(d-1)}$, which is further lower bounded by the expression of \cref{eqn:lb:bounded}.

For $d=2$, our construction is a sheared $h\times h$ grid (an axis-parallel grid would work equally well for $d=2$), and the bound becomes $\Omega(n^{1/3}/c^{2/3})$, matching the result from \cite[Lemma~19]{DriemelM0SW25}. 

\subsubsection{Construction of the instance}
The idea is to construct a suitably sheared grid in $d$-dimensional space, and to place $h^2$ small cubes of side length $k$, such that input points are contained only within these cubes. The cubes are also sufficiently separated so that the MST will never connect back and forth across boxes, but needs to connect entirely within the cubes, and with a skeleton that connects the cubes with one another. At most one of the $h^2$ cubes will be ``expensive'', i.e., have a high-cost MST, and it will take a significant number of queries to find it or decide that all cubes are cheap.

\textbf{The sheared integer lattice.} For $(u,v)\in [h]\times [h]$ and $t\in[d]$ let $\ell_t(u,v)=u+tv$. The cube with index $(u,v)$ has its origin $o(u,v)$ on the lattice at coordinates $o(u,v)_t=2k\cdot \ell_t(u,v)$, for all $t\in[d]$. Each such $d$-dimensional cube has side length $k$ and there are $h^2=R$ cubes in total. We will evenly distribute the $n$ input points by placing $k$ points inside each cube, i.e., there are $Rk = n$ points in total. See \cref{fig:lb:basicstructure} (left) for an illustration.

The $t$-range of a cube is the set of values its points may take in coordinate $t$. The $t$-range determines $\ell_t=\ell_t(u,v)$, because cubes are disjoint, so that ranges with different $\ell_t$ are disjoint. Two values $\ell_t,\ell_{t'}$ with $t\ne t'$ form a linear system and thus determine $(u,v)$ (this will be made explicit in our proofs). All coordinates of all cubes are bounded by at most $2k(h-1 + (d-1)(h-1))+k = k(2dh -2d +1) \leq 2kdh \leq kh^2=n$, since $h\ge 2d$.

\textbf{Two gadgets and the instances.}
Let $C=\{(i,i,\ldots,i)\mid i\in[k]\}$, denote the diagonal \emph{cheap gadget}, and let $E=\{(\gamma_0i,\gamma_1i,\ldots,\gamma_{d-1}i)\bmod k\mid i\in[k]\},$
with parameters $\gamma_0=1$ and $\gamma_1,\dots,\gamma_{d-1}\neq 0$ (to be specified in \cref{lem:lb:witness}) be the packing that we call \emph{expensive gadget}. Since $k$ is prime (so modular arithmetic is over $\mathbb{F}_k$), we have that in both gadgets $C$ and $E$, each coordinate takes each value in $[k]$ exactly once. See \cref{fig:lb:basicstructure} for illustrations.

Now we let instance $P_0$ place a translate of gadget $C$ in every of the $R$ cubes. For each $j\in \lbrace 1,\ldots,R\rbrace$, $P_j$ is the same as $P_0$ except that one specific cube indexed by $j$ holds a translate of the expensive gadget $E$, instead of the cheap gadget $C$. By construction each instance is a set of $n=Rk$ points.

\subsubsection{The expensive gadget and MST cost separation between instances}

Next, we show the following two properties of our gadgets. \cref{lem:lb:witness} shows the existence of a suitable parameterization $\gamma=(\gamma_0,\ldots,\gamma_{d-1})$ that makes the gadget $E$ particularly expensive. \cref{lem:lb:costs} relates the cost of the MST between the instances providing a strong separation.

\begin{lemma}
\label{lem:lb:witness}
There exists a choice of $\gamma_0,\gamma_1,\dots,\gamma_{d-1}\in\mathbb F_k\setminus\{0\}$, such that any two distinct points of gadget $E$ are at Euclidean distance at least $\frac{1}{2}(k-1)^{(d-1)/d}$.
\end{lemma}

\begin{proof}
Recall that we have already fixed $\gamma_0=1$. It remains to specify the other parameters of gadget $E$ to establish the lemma.
Let $\delta=\lceil\frac12(k-1)^{(d-1)/d}\rceil-1$, and note that $(2\delta)^d<(k-1)^{d-1}$. For $x \in \mathbb{F}_k$, we denote by $|x|_k = \min_{m \in \mathbb{Z}} |x - mk|$ the circular (Lee) distance from $x$ to $0$ in $\mathbb{F}_{k}$. We call $\gamma=(\gamma_0,\gamma_1,\ldots,\gamma_{d-1})$ bad if there exists $i\in \mathbb F_k\setminus \{0\}$ such that $|\gamma_t i|_k\leq\delta$ for every coordinate $t\in [d]$.

We show next that there exists a choice of $\gamma$ which is not bad.
Since $i\neq 0,\gamma_t\neq 0$ for all $t$, and we are working over the prime field $\mathbb{F}_k$, any bad tuple $\beta = (\gamma_0 i,\ldots,\gamma_{d-1} i) \bmod k$ consists of \emph{nonzero} residues with $|\cdot|_k\leq\delta$, so there are at most $(2\delta)^d$ such tuples $\beta$. Each $\beta$ determines a choice of $\gamma$. Since $\gamma_0=1$, we have $\beta_0=i \bmod k$, and each nonzero $i$ has an inverse $i^{-1}$ modulo $k$. Thus, $\gamma_t=(\gamma_t i)\,i^{-1}$ for all $t\in [d]$. Since $\gamma_0=1$ is set, there are $(k-1)^{d-1}>(2\delta)^d$ possible choices of $\gamma$, so at least one is not bad.

Now, let $\gamma$ be not bad. Then for each $i\neq 0$ there exists a coordinate $t$ with $|\gamma_t i|_k\geq \delta+1$. For any two distinct points $e'\neq e'' \in E$, the point $\eta = (e'-e'' ) \bmod k \neq 0$ is also in $E$. Thus, $\eta$ has a coordinate $t'$ with $|\eta_{t'}|_k \geq \delta+1$. The Euclidean distance $\| e'-e''\|_2$ is at least $| e'_{t'}-e''_{t'}|\geq|\eta_{t'}|_k \geq \delta+1 \geq \frac{1}{2}(k-1)^{(d-1)/d}$, as claimed.
\end{proof}

\begin{lemma}
\label{lem:lb:costs}
It holds that $\MST(P_0)\le 4\sqrt d\,Rk$, and for every $j\geq 1$, we have that $\MST(P_j) >c\,\MST(P_0)$.
\end{lemma}

\begin{proof}
We construct the following spanning tree for $P_0$. First, inside each cube (there are $h^2$ of them) carrying a cheap gadget $C$, join consecutive points on the diagonal, which costs $(k-1)\sqrt d$. Second, for each $u\in [h-1]$ and each $v\in [h]$, connect the last point of cube $(u,v)$ to the first point of cube $(u+1,v)$. The effect of this is that all coordinates of the origin of cube $(u,v)$ grow by $2k$ while the endpoints subtract $k-1$ relative to their origin. So by the Pythagorean theorem, this costs 
$\sqrt{ (2k-(k-1))^2 \cdot d } = (k+1) \sqrt{d}$ per edge, and there are $h (h-1)$ such edges. Third, for each $v\in [h-1]$ connect the origins of cubes $(0,v)$ and $(0,v+1)$. The origins differ by $2k\cdot 0 , 2k\cdot 1,\ldots, 2k\cdot (d-1)$, in the respective coordinates. Using the known formula for the sum of squares from $0^2$ to $(d-1)^2$, each of $h-1$ such edges costs at most 
\[
\sqrt{(2k\cdot 0)^2 + \ldots + (2k\cdot (d-1))^2} = 2k\sqrt{\frac{(d-1)\cdot d \cdot (2d-1)}{6}} \leq 2k\sqrt{\frac{d^3}{3}} \leq 1.2 k d^{3/2}.
\]
Since $d\leq h$, summing all edges yields an overall bound of
\[
\MST(P_0) \leq h^2(k-1) \sqrt{d} + h (h-1) (k+1) \sqrt{d} + (h-1) \cdot 1.2 k d^{3/2} \leq 4h^2k\sqrt{d} = 4\sqrt{d}Rk.
\]

For $P_j$ with $j\geq 1$, let $S$ be the translated instance of the expensive gadget $E$. Since $S\subseteq P_j$, any spanning tree of $P_j$ is a Steiner tree of $S$ by definition. If we denote the cost of the optimal Steiner tree of $S$ with $ST(S)$, by the well-known relation between Euclidean MST and Steiner trees (\cite[Th.~3.3]{vazirani2001approximation}) we have
$\MST(S)\leq 2 ST(S) \leq 2\MST(P_j)$. Every edge of a spanning tree of $S$ has length at least $\frac{1}{2}(k-1)^{(d-1)/d}$ by \cref{lem:lb:witness}, and there are $k-1$ such edges. Using $k\geq 4$, it thus holds that
\[
\MST(P_j)\geq \frac{(k-1)^{2-1/d}}{4}  \geq \frac{k^{2-1/d}}{8}  > \frac{k}{8} \cdot K^{\frac{d-1}{d}} = \frac{k}{8} \cdot 32 c\sqrt{d} R = 4c\sqrt{d}Rk \geq c\cdot \MST(P_0). 
\]
\end{proof}

\subsubsection{A box inspects few cubes}

All points have integer coordinates in $[n]$, so replacing each side of a box (closed, open or half-open, with real or infinite endpoints) by the integers of $[n]$ it contains changes no answer. A side containing no such integer gives count $0$ on every instance. So we consider only closed boxes with integer endpoints.

For some high-level intuition, every 1D projection (marginal) of the two gadgets $C$ and $E$ has the exact same point counts, so an orthogonal range query can only tell them apart if it simultaneously cuts a cube in at least two dimensions. However, because the cubes are arranged via linear progressions $\ell_t(u,v) = u + tv$, any single query box can cut multiple dimensions of at most $2d(d-1) = O(d^2)$ cubes, so the information gain from each such query is strongly restricted. This will be exploited to show that many queries are necessary.

Fix such a box $B=\prod_{t\in[d]}[\alpha_t,\beta_t]$. Say that $B$ \emph{meets} a cube if $B$ contains a point of $o(u,v)+[k]^d$, and that $B$ \emph{touches} the cube if $B$ meets it and, for at least two coordinates $t$, the interval $[\alpha_t,\beta_t]$ does not contain the $t$-range of the cube.

\begin{lemma}
\label{lem:touch}
$B$ touches at most $2d(d-1)$ cubes. If $B$ does not touch cube $j$, then $|B\cap P_0|=|B\cap P_j|$.
\end{lemma}

\begin{proof}
If $[\alpha_t,\beta_t]$ meets the $t$-range of a cube but does not contain it, then $\alpha_t$ or $\beta_t$ lies in that range. So for any touched cube there exist at least two distinct coordinates $t\ne t'$ and endpoints $e\in\{\alpha_t,\beta_t\}$ and $e'\in\{\alpha_{t'},\beta_{t'}\}$ lying in its $t$-range and $t'$-range, respectively. 
Since the cubes are disjoint along each coordinate, $e$ and $e'$ uniquely determine $\ell_t=\ell_t(u,v)$ and $\ell_{t'}=\ell_{t'}(u,v)$. By definition we have that 
\begin{align*}
    u + t \cdot v = \ell _{t} \quad \text{and} \quad u + t' \cdot v = \ell _{t'}.
\end{align*}
Since $t\neq t'$, the determinant of this system equals $(1\cdot t') - (1\cdot t)= t'-t \neq 0$, and hence the cube index $(u,v)$ is uniquely determined. There are $\binom d2\cdot4=2d(d-1)$ choices of $(t,t',e,e')$. Since each touched cube corresponds to at least one such tuple, and each tuple corresponds to at most one unique cube, $B$ can touch at most $2d(d-1)$ cubes.

For the second claim, suppose $B$ does not touch cube $j$. Since the instances differ only in cube $j$, it suffices to compare counts restricted to cube $j$. In extreme cases, if $B$ misses the cube, both counts are $0$ and if $B$ entirely contains the cube, both are $k$. Otherwise, since by assumption $B$ does not touch cube $j$, $[\alpha_t,\beta_t]$ cannot cut its $t$-range for more than one $t$. Thus it cuts for exactly one $t$ and contains the cube's entire range in all other $d-1$ coordinates. Then, the count is the number of integers in $[\alpha_t,\beta_t]$ that lie in that range, because $C$ and $E$ each take every value of coordinate $t$ exactly once. Since this number depends only on $B$ and the cube's $t$-range, not on the type of gadget, it is identical for both instances, so we can conclude that $|B\cap P_0|=|B\cap P_j|$.
\end{proof}

We are now ready to prove \cref{thm:lb} for the fixed choice of $n$. We prove the padding extension to arbitrary $n\geq n_0$ and to the emptiness and sampling query model in the next two subsections, thus completing the proofs of \cref{thm:lb:main-intro,thm:lb}.

\begin{proof}[Proof of \cref{thm:lb} for a fixed value of $n$]
Fix the coins $r$ of the algorithm $\mathcal A$. Let $J_r$ be the set of cubes touched by queries on input $P_0$, and let $Q_r$ be the number of these queries.

As long as $j\notin J_r$, induction over the queries shows that with coins $r$ the algorithm receives the same answers on $P_j$ as on $P_0$, by \cref{lem:touch}. 
In the first step $t=1$, the coins are fixed, and there were no previous queries. Thus, the first query is determined and as $j\notin J_r$, the answer is determined and yields the same count information on both instances by \cref{lem:touch}.
Let us assume that, up to query $t\geq 1$, the algorithm has performed exactly the same queries and received the same answers on both instances $P_{0}$ and $P_{j}$. Since an algorithm calculates its next query $B_{t+1}$ based solely on the previous queries, answers, and the fixed random bits $r$, $B_{t+1}$ will also be identical for $P_{0}$ and $P_{j}$. Again, since $j\notin J_r$, \cref{lem:touch} ensures that this yields the same answer $|B_{t+1}\cap P_0|=|B_{t+1}\cap P_j|$ on both instances.

Thus, the algorithm goes through the same states and terminates with the same output $v$. 
Assume that $v$ is a $c$-approximation for $P_0$ and $P_j$ simultaneously. Then $\MST(P_j)\leq v \leq c\MST(P_0)$. However, adding the bound from \cref{lem:lb:costs} to the right implies that $\MST(P_j)\leq v \leq c\MST(P_0) < \MST(P_j)$, which is a contradiction. Thus, $v$ must be wrong on $P_0$ or on $P_j$.

Further, it holds for every cube $j$ that
\[
  1\le\Pr[\mathcal A\text{ fails on }P_0]+\Pr[\mathcal A\text{ fails on }P_j]+\Pr[j\in J_r]\le\frac23+\Pr[j\in J_r],
\]
since the events are covering all possibilities and the failure probability of the algorithm was assumed to be bounded by ${1}/{3}$.

Now, define indicator random variables $X_j$ for every cube $j$, for the event that the cube was touched by the queries, i.e., $X_j = \mathds{1}[j\in J_r]$, and note that their sum $\sum_{j=1}^R X_j$ equals the number of touched cubes $|J_r|$.

Summing the expectation over the $R$ cubes gives 
\[\mathbb E[|J_r|] = \sum_{j=1}^R \mathbb E[X_j] = \sum_{j=1}^R \Pr[j\in J_r] \geq R/3.\]
By construction, we have that $n=Rk\leq 2RK = 2R^{(2d-1)/(d-1)}\cdot (32c\sqrt{d})^{d/(d-1)}$. Rearranging yields $R\geq {(n/2)^{(d-1)/(2d-1)}}/{(32c\sqrt d)^{d/(2d-1)}}$.

Finally, by \cref{lem:touch} the number of touched cubes per query is bounded, and thus we have that $Q_r \geq |J_r|/(2d(d-1))$. Overall, we obtain that 
\begin{align*}
    \mathbb E[Q_r]
    &\geq \frac{\mathbb E[|J_r|]}{2d(d-1)}
    \geq \frac R{6d(d-1)}
    \geq \frac{(n/2)^{(d-1)/(2d-1)}}{(6d(d-1))(32c\sqrt d)^{d/(2d-1)}}.
\end{align*}
\end{proof}

\subsection{Extension to larger values of \texorpdfstring{$n$}{n}}

\begin{proof}[Proof of \cref{thm:lb} for larger values of $n$]
Let $K(h)=(32c\sqrt d\,h^2)^{d/(d-1)}$ and let $n\geq n_0=$ \\ $=8d^2(128c\,d^{5/2})^{d/(d-1)}$. Let $h\geq 2d$ be the largest integer with $2h^2 K(h)\leq n$. Such an integer exists, since for $h=2d$ we have $2h^2 K(h) = 2(2d)^2 K(2d)= 8d^2\cdot (32c\sqrt{d}\cdot (2d)^2)^{d/(d-1)}= n_0$. 

Let $R=h^2$ and $K=K(h)$, and let $k$ be the largest prime with $k\leq n/R$. Since $2RK\leq n$, by the Bertrand-Chebyshev theorem there must be a prime between $n/(2R)$ and $n/R$. By the maximality of choice of $k$, we have $K\leq n/(2R) < k$.

The lemmas used for the proof of \cref{thm:lb} for the fixed value of $n$ use only that $k$ is a prime larger than $K$. We add to every instance $P_i$, $i\in [h^2+1]$, that had $Rk$ points, further $m=n-Rk<Rk$ points with coordinates $(2kdh+i,\dots,2kdh+i)$, for all $i\in[m]$. Their coordinates lie above those of the cubes (whose maximum coordinate is $2kd(h-1)+k$) and below $2kdh+m\leq Rk+m=n$. Thus, the input is contained in $[0,n]^d$. All instances agree on these points, so \cref{lem:touch} and the proof of \cref{thm:lb} are unaffected. 

In the spanning tree of $P_0$ these points add $(m-1)\sqrt d$ for edges among them, and \\ $2k\sqrt{\sum_{i=1}^d (dh- i(h-1))^2}$ for the edge to the rest of $P_0$. Overall, the added edges sum to at most $m\sqrt{d} + 2dhk\sqrt{d} \leq Rk\sqrt{d} + h^2 k\sqrt{d} \leq  2Rk\sqrt{d}$. Thus, $\MST(P_0)\le 6\sqrt d\,Rk$. The lower bound on $\MST(P_j)$, for $j>0$, holds with the same proof as in \cref{lem:lb:costs}. Since $k\geq 8$, we get $\MST(P_j) \geq \frac{1}{4}(k-1)^{2-1/d}\geq\frac{3}{16}k^{2-1/d} > \frac{3}{16}k\cdot K^{1-1/d} = 6c\sqrt d\,R k \geq c\cdot \MST(P_0)$. 

Following the proof of \cref{thm:lb} for the fixed $n$, the algorithm makes at least $R/\left(6d(d-1)\right)$ queries in expectation on $P_0$. Since $h\geq 4$, we have $R\geq \frac{16}{25} (h+1)^2$. By the maximality of the choice of $h$, we have $(h+1)^2 K(h+1) >\frac{n}{2}$, which, after substituting $K(h+1)$ and rearranging, gives $(h+1)^2>(n/2)^{(d-1)/(2d-1)}/(32c\sqrt{d})^{d/(2d-1)}$. Therefore, for all $n\geq n_0$ the expected number of queries is at least
\[
  \frac{16}{25}\cdot\frac{(n/2)^{(d-1)/(2d-1)}}{6d(d-1)\,(32c\sqrt d)^{d/(2d-1)}},
\]
as claimed.
\end{proof}

\subsection{Extension to the emptiness query and uniform sampling model}\label{app:LBextension}
The lower bound of \cref{thm:lb} also holds with emptiness queries (whether $B\cap P=\emptyset$) and uniform sampling queries (returning a uniform point in $P$).
\begin{itemize}
\item \textbf{Emptiness queries} are determined by the count $|B\cap P|>0$, so they reveal no more information than counting queries (\cref{lem:touch}).
\item \textbf{Sampling queries} can be coupled directly via the random coins: index all $n$ points of each $P_{j}$ as pairs $(i,\ell)$, where $i\in\{1,\ldots,R\}$ is the cube index (with $\ell\in[k]$) or $i=R+1$ for the $m$ shared padding points that extend to arbitrary $n$ (with $\ell\in[m]$, or $m=0$ for fixed $n$). Since every instance $P_j$ has the exact same number of points in each group $i$, we can include an independent uniformly random pair $(i_t,\ell_t)$ in the coins $r$ to serve as the answer to the $t$-th sampling query.
Then redefine $J_r$ to include all cubes touched by emptiness queries (\cref{lem:touch}) plus the cube $i_t$ returned by each sampling query $t$ (if $i_t\in\{1,\ldots,R\}$). For any $j\notin J_r$, no emptiness query touches cube $j$ (so its answer matches on $P_0$ and $P_j$ by \cref{lem:touch}), and every sampling query has $i_t\neq j$ (so the point indexed by $(i_t,\ell_t)$ has identical coordinates in $P_0$ and $P_j$).
\end{itemize}
Since each emptiness query adds at most $2d(d-1)$ cubes to $J_r$ and each sampling query adds at most $1\leq 2d(d-1)$ cube (for $d\geq 2$), the proof of \cref{thm:lb} yields again $\mathbb{E}[Q_r]\ge R/(6d(d-1))$ unchanged. This extends the result to the full breadth of access models as specified in \cref{thm:lb:main-intro}.

\section{Conclusion}
We studied the problem of estimating the Euclidean Minimum Spanning Tree (MST) weight of a set $P\subseteq [\Delta]^d$ of $n$ points with a sublinear number of queries. 
In both, the most popular \emph{range-counting} and \emph{sampling} models, our algorithm estimates the weight of the MST within a factor of $1\pm\varepsilon$ with probability at least $1-\delta$, using
$n^{(d-1)/(2d-1)}(d/\varepsilon)^{O(d)}\mathrm{polylog}(\Delta)\log(1/\delta)$
queries. For any constants $d,\eps$, this yields the first $o(n^{1/2})$ bound, improving over prior $O(n^{1/2})$ results.

Our complementing lower bounds on the number of queries in these models show that for any constant dimension $d\geq 2$ and any constant approximation factor, $\Omega(n^{(d-1)/(2d-1)})$ queries are necessary. This generalizes and improves prior $\Omega(n^{1/3})$ results against constant approximations from $d=2$ to any constant $d\geq 2$, and matches the upper bound up to polylogarithmic factors.

Despite matching the complexity with respect to $n$ when $d,\eps$ are constant, it remains an open problem to settle the complexity of MST estimation in sublinear query models in terms of the approximation parameter $\eps$ and in arbitrary dimension $d$.

\section*{Acknowledgements}

Alexander Munteanu was supported by the German Research Foundation (DFG) - grant MU 4662/2-1 (535889065) and by the TU Dortmund - Center for Data Science and Simulation (DoDaS).

Ioannis Psarros was supported by the European Union’s Horizon Europe Research and Innovation programme, under the RenAI project (GA No. 101291378). 
Views and opinions expressed are however those of the author(s) only and do not necessarily reflect those of the European Union. Neither the European Union nor the granting authority can be held responsible for them.

\bibliography{EMST_ArXiV.bib}

\appendix
\crefalias{section}{appendix}
\crefalias{subsection}{appendix}

\section*{AI Statement}
The authors used Anthropic Claude Fable 5.1, Claude Opus 5.5, and Google Gemini 4 Carbon to assist with improving the presentation of this paper, including polishing the writing and creating figures to illustrate the proofs more clearly.
The observation that the upper bound is attained through a specific balance of the three regimes emerged during discussions between the authors and Claude (first Fable 5.1, then Opus 5.5). For the lower bound, the original research idea, technical contribution, and mathematical argument of the authors was reviewed and refined in interaction with the AI models. 
The authors carefully reviewed all AI-assisted content and take full responsibility for the correctness of all statements, proofs, and results presented in this paper.

\end{document}